\documentclass[aps,prd,longbibliography,nofootinbib]{revtex4-2}

\RequirePackage{array}[=2016-10-06]
\usepackage{graphicx}
\usepackage{amsmath,amssymb,bm}
\usepackage{siunitx}
\usepackage{booktabs}
\usepackage{microtype}
\usepackage{hyperref}
\hypersetup{colorlinks=true,allcolors=blue,
  pdftitle={Spectroscopic Error-Budget Model for the Habitable Worlds Observatory},
  pdfauthor={Slava G. Turyshev}}
\usepackage{comment}
\usepackage{attachfile2}

\newcommand{\FRN}{\mathrm{FRN}}
\newcommand{\WFE}{\mathrm{WFE}}
\newcommand{\SNR}{\mathrm{SNR}}
\newcommand{\Cov}{\mathrm{Cov}}
\newcommand{\Var}{\mathrm{Var}}
\newcommand{\Tr}{\mathrm{Tr}}

\newcommand{\lam}{\lambda}
\newcommand{\lamref}{\lambda_0}
\newcommand{\Dtel}{D}
\newcommand{\IWA}{\mathrm{IWA}}
\newcommand{\OWA}{\mathrm{OWA}}

\newcommand{\etalgo}{\eta_{\rm alg}}

\newcommand{\Craw}{C_{\rm raw}}
\newcommand{\Cstab}{C_{\rm stab}}

\newcommand{\Sigmas}{\bm\Sigma_s}
\newcommand{\Sigmad}{\bm\Sigma_d}

\newcommand{\Sigmaspeck}{\bm\Sigma_{\rm speck}}
\newcommand{\Sigmadet}{\bm\Sigma_{\rm det}}
\newcommand{\Sigmacal}{\bm\Sigma_{\rm cal}}

\newcommand{\Sigmaph}{\bm\Sigma_{\rm ph}}
\newcommand{\Sigmalam}{\bm\Sigma_{\lambda}}
\newcommand{\SigmaLSF}{\bm\Sigma_{\rm LSF}}
\newcommand{\Sigmafr}{\bm\Sigma_{\rm fringe}}
\newcommand{\Sigmaext}{\bm\Sigma_{\rm ext}}
\newcommand{\Sigmaast}{\bm\Sigma_{\rm astro}}

\newcommand{\Mproc}{\bm M}
\newcommand{\Hextract}{\bm W}
\newcommand{\Hfilt}{\bm H}

\newcommand{\dvec}{\bm d}
\newcommand{\svec}{\bm s}

\newcommand{\mvec}{\bm m}

\newcommand{\nvec}{\bm n}
\newcommand{\avec}{\bm a}
\newcommand{\Fmat}{\bm F}
\newcommand{\Mmat}{\bm T}

\newcommand{\Sigmaunc}{\bm\Sigma_{\rm uncorr}}
\newcommand{\Sigmacorr}{\bm\Sigma_{\rm corr}}

\newcommand{\Sigmamodel}{\bm\Sigma_{\rm model}}
\newcommand{\Sigmastar}{\bm\Sigma_{\star}}
\newcommand{\Sigmaexo}{\bm\Sigma_{\rm exozodi}}
\newcommand{\Sigmazodi}{\bm\Sigma_{\rm zodi}}
\newcommand{\Sigmafp}{\bm\Sigma_{f_p}}

\newcommand{\Sigmavis}{\bm\Sigma_{\rm visit}}

\newcommand{\Mspec}{m_{\rm marg}}

\newcommand{\Rspec}{\mathcal{R}}
\newcommand{\Bspec}{\mathcal{B}}
\newcommand{\Npix}{N_{\rm pix}}
\newcommand{\Nlam}{N_{\lambda}}
\newcommand{\Ntrial}{N_{\rm trial}}
\newcommand{\PFA}{P_{\rm FA}}
\newcommand{\PMD}{P_{\rm MD}}
\newcommand{\erfc}{\mathrm{erfc}}

\newcommand{\dlami}{\delta\lambda_i}
\newcommand{\dlamvec}{\delta\bm\lambda}
\newcommand{\betavec}{\bm\beta}

\newcommand{\dlamj}{\delta\lambda_j}

\newcommand{\T}{^{\mathsf T}}
\newcommand{\dd}{\mathrm{d}}

\begin{document}

\title{Spectroscopic Error-Budget Model for the Habitable Worlds Observatory}


\author{Slava G. Turyshev}
\affiliation{%
Jet Propulsion Laboratory, California Institute of Technology,\\
4800 Oak Grove Drive, Pasadena, CA 91109-0899, USA
}%
\date{November 20, 2026}

\begin{abstract}
Reflected-light spectroscopy of Earth analogs with the Habitable Worlds Observatory (HWO) must recover spectral structure at planet--star flux ratios of order $10^{-10}$. We present an analytic error budget that connects observatory disturbances and instrument calibration to the covariance and mean bias of an extracted spectrum. For a two-roll angular differential observation, a one-sided disturbance power spectrum and Gaussian finite-visit moments determine the linear and quadratic differential stellar intensity. Photon noise from the mean leakage, wavelength and line-spread calibration, fringing, color response, polarization and extraction uncertainty propagate through the specified reduction. We test the chain in a count-level simulation of the oxygen A band for a synthetic Sun--Earth analog at 10~pc. With the model covariance, the predicted band-amplitude standard error is 0.487 and independent simulations give 0.483. Diagonal weighting gives an actual standard error of 0.785. With 17 independent reference spectra drawn from the target covariance and a known photon diagonal, fitting one chromatic mode gives a median standard error of 0.574. At a matched empirical false-alarm rate of 1\%, halving the disturbance RMS raises count-level recovery from 38.8\% to 65.5\%. We specify the inputs that exposure-time, yield and retrieval calculations require to apply these results to a selected instrument. The numerical performance values describe the prescribed atmosphere proxy, optical response and observing sequence.
\end{abstract}
\keywords{Habitable Worlds Observatory; coronagraphy; optical error budgeting; wavefront sensing and control; flux-ratio noise; exoplanet detection.}

\maketitle


\section{Introduction}
\label{sec:intro}

The Habitable Worlds Observatory (HWO) is being formulated to detect and characterize terrestrial planets in reflected
light around nearby stars. For Earth analogs in the visible, the planet--star flux ratio is of order $10^{-10}$, so the
spectroscopic problem is fundamentally different from conventional photon-limited spectroscopy \cite{Astro2020, FeinbergZiemer2024HWOEngineering}. The central challenge
is not merely to accumulate sufficient counts in narrow wavelength bins, but to control, calibrate, and correctly
propagate the correlated residuals that remain after stellar-light suppression and post-processing. In this regime, the
limiting quantity for biosignature spectroscopy is the covariance of the extracted spectrum, not the diagonal noise per
channel alone.

This distinction is especially important for HWO because many of the dominant residuals are intrinsically spectral.
Residual speckles move and deform chromatically; wavelength calibration can drift; the line-spread function (LSF) can
change with time, field position, and detector state; fringing and extraction systematics can imprint long-range or
quasi-periodic covariance; and continuum-removal choices can either suppress broad correlated modes or discard
astrophysically valuable information. These effects are not well represented by a scalar “noise floor.” Instead, they
must be propagated as structured covariance into the actual estimators used for planet detection, molecular template
matching, and atmospheric retrieval.

The need for an explicitly spectroscopic budget is also methodological. In broadband imaging, science closure is often
expressed through a scalar performance variable such as flux-ratio noise or required exposure time. In spectroscopy,
that closure is incomplete because the data product is a vector and the relevant estimators are inherently
covariance-weighted. Modern high-contrast spectroscopy therefore requires an error-budget framework that connects:
(i) coronagraphic residual starlight and its disturbance dependence, (ii) detector and calibration systematics,
(iii) spectral extraction and post-processing operators, and (iv) the template spaces used for planet detection and
molecular inference. This paper is intended to provide that connection.

The present work is deliberately parallel to, but distinct from, a companion HWO coronagraph disturbance-to-FRN framework \cite{Turyshev2026HWOErrorBudget}. The coronagraph paper establishes how observatory disturbances, wavefront stability, and residual leakage map into science-facing imaging metrics. Here we treat those outputs---throughput, raw leakage, contrast stability, and visit-level disturbance covariance---as spectroscopy inputs and develop the additional formalism required to propagate them into the covariance of an extracted spectrum. In that sense, the present paper is not a rephrasing of the imaging budget in smaller wavelength bins; it is the spectroscopy-specific continuation of the same systems-engineering logic.

Greco and Brandt measured spectral covariance in high-contrast integral-field data and propagated it into atmospheric inference \cite{GrecoBrandt2016SpectralCovariance}. Forward-modeled matched filters account for the way a subtraction algorithm changes the signal \cite{Ruffio2017MatchedFilter,Pueyo2016FMKLIP}. Landman et al.\ investigated the spectral-resolution and bandwidth trade under detector constraints \cite{Landman2023TradeoffsIFS}. For HWO, Ruffio et al.\ combined diagonal noise with chromatically correlated speckles, matched molecular templates across resolving powers and examined continuum removal in simulations of Earth analogs around 164 stars \cite{Ruffio2025MHRS}. Wolff et al.\ included a Gaussian-process noise model in reflected-light atmospheric retrievals and quantified the dependence on correlation length \cite{Wolff2026Correlated}. Wang, Huber and Quanz derived an empirical relation between correlated-noise amplitude and retrieved abundance uncertainty \cite{Wang2026Correlated}. These studies establish the science consequences of a spectral noise model.

The central thesis is that a reviewable HWO spectroscopic budget must treat the covariance of the extracted spectrum
as the primary science-facing quantity. Once that covariance is available, three classes of performance metrics follow
naturally: the significance of planet detection, the significance of individual molecular templates after projection
against nuisance subspaces, and the precision with which atmospheric or planetary parameters may be inferred. The
mathematical problem is therefore not only to estimate signal and variance, but to propagate the full residual
covariance from observatory disturbances and calibration errors into estimator space.

Accordingly, the objectives of this paper are fivefold. First, we define top-level spectroscopic performance metrics
that remain valid across low-, moderate-, and high-resolution observing modes. Second, we propagate coronagraphic
disturbances into spectral covariance using wavelength-dependent Jacobians and explicit extraction operators. Third, we
carry spectroscopy-specific calibration terms---wavelength-solution errors, LSF variability, cross-talk, fringing, and
extraction residuals---on the same footing as residual speckles. Fourth, we translate those covariance terms into
quantitative planet- and molecule-detection metrics. Fifth, we identify the machine-consumable products required by
exposure-time, yield, and retrieval tools if spectroscopy is to be closed at the project level.

The framework developed here is analytic by design. It is not intended to replace nonlinear end-to-end simulations or
pipeline-specific injection-recovery studies. Rather, it serves as a compact analytic model that exposes the
dominant scalings, clarifies which branches are physics-based and which are margin-based, and provides a common
interface between integrated coronagraph modeling, spectrograph calibration, extraction algorithms, and atmospheric
retrieval. In that role, it is intended to help transform HWO spectroscopy from a collection of subsystem performance
claims into a quantitatively closed disturbance-to-science error budget \cite{StarkEtAl2024YieldMargin}.

This paper is organized as follows. Section~\ref{sec:metrics} defines the science-facing spectroscopic metrics, including covariance-weighted planet and molecule detection statistics and the spectroscopic analogue of FRN. Section~\ref{sec:measurement_model} constructs the detector-to-spectrum measurement model, including the baseline ADI branch, alternate COPP concepts, and the mapping from detector-space covariance to flux-ratio covariance. Section~\ref{sec:cov_taxonomy} introduces the covariance taxonomy used throughout the paper, and Section~\ref{sec:speckle_covariance} propagates coronagraph disturbances into residual-starlight covariance through wavelength-dependent Jacobians and visit-level temporal closure. Section~\ref{sec:spec_cal} develops spectroscopy-specific calibration branches, while Section~\ref{sec:detector_cov} treats detector, electronics, and shared calibration covariance. Sections~\ref{sec:filtering} and \ref{sec:trades} address continuum filtering, template-space choices, and the trade among spectral resolution, bandwidth, detector format, and covariance structure. The count-level oxygen demonstration in Sec.~\ref{sec:worked} tests this chain with both model and estimated covariance weights. Section~\ref{sec:deliverables} specifies the machine-consumable products required for project closure, and Section~\ref{sec:validation} outlines the validation program. Section~\ref{sec:discussion} interprets the control trade, finite-reference penalty and spectral-coverage limits. The main conclusions are summarized in Section~\ref{sec:conclusions}.

\subsection{Baseline operating branch, driving case, and interface to the broadband FRN budget}
\label{sec:baseline_branch}

Observing Scenario~1 (OS-1) in the HWO coronagraph post-processing study combines reference-star operations and rolled science exposures \cite{McElwain2026COPP,Liu2026HWOArchitectures}. We use a reduced two-roll angular differential imaging (ADI) sequence. The two rolls represent the science differential. Reference acquisition, maintenance and overheads require additional timeline inputs in a mission study. Reference-star differential imaging (RDI) uses a different reference and noise model \cite{Marois2006ADI,SoummerEtAl2012KLIP}. A budget instance records the stellar spectrum and distance, planet geometry and spectrum, telescope and mask, band and resolving power, live time per roll, visit separation, detector cadence, extraction aperture and search hypothesis. These quantities determine both mean signal and noise. The working angle in diffraction units is the observed angular separation $\theta$ divided by $\lambda/D$.

For a driving target and observing mode \cite{MamajekStapelfeldt2024HWOStarList} we record

\begin{equation}
\mathcal D_{\rm drv}
\equiv
\left\{
\lambda_c,\,
\Delta\lambda,\,
\rho_{\rm obs},\,
f_{p,\rm req},\,
\SNR_{\rm req},\,
t_{\rm alloc}
\right\}_{\rm drv},
\label{eq:Ddrv_spec}
\end{equation}
and accept as optical inputs the broadband coronagraph products
\begin{equation}
\mathcal B_{\rm spec,0}^{(\mathrm{OS1,ADI})}
\equiv
\left\{
\tau_{\rm core}(\lambda,\rho),\,
\Craw(\lambda,\rho),\,
\Cstab(\lambda,\rho),\,
\Cov(\Delta\bm M),\,
\etalgo(\lambda,\rho)
\right\}_{\rm drv},
\label{eq:Bspec0}
\end{equation}
which are inherited from the broadband budget \cite{Turyshev2026HWOErrorBudget}. Here $\Delta\bm M=\bm M_A-\bm M_B$ is the difference between the exposure-weighted mean disturbance vectors of two visits. Its covariance supplies the linear disturbance block in Eq.~\eqref{eq:psd}. For a quadratic intensity response one also needs the covariance of the difference in raw second moments, $\Delta S=S_A-S_B$, and its cross-covariance with $\Delta\bm M$ [Eqs.~\eqref{eq:delta_intensity}--\eqref{eq:speck}].

All wavelength-dependent quantities should therefore be understood as mode-dependent,
\begin{equation}
Q \rightarrow Q^{(m_{\rm mask},m_{\rm band},m_{\rm WFSC},m_{\rm COPP})},
\label{eq:mode_labels_spec}
\end{equation}

The mode labels denote the mask, passband, wavefront sensing and control (WFSC) state, and coronagraph post-processing (COPP) branch. ADI is used for the worked example. Alternate reductions require a separate transfer function and throughput calibration.

We use electron counts for detector samples, electron rates per second, and the dimensionless planet--star flux ratio $f_p$ for a calibrated science channel. One part per trillion (ppt) in flux ratio is $10^{-12}$. A channel's flux-ratio noise (FRN) is the square root of its diagonal covariance element. A native spectral bin, an independent resolution element and a detector pixel can have different widths.

Tables~\ref{tab:nomenclature_core} and \ref{tab:nomenclature_model} summarize the core notation  used throughout the paper.

\begin{table*}[!t]
\caption{Core abbreviations and performance quantities.}
\label{tab:nomenclature_core}
\setlength{\tabcolsep}{4pt}
\renewcommand{\arraystretch}{1.05}
\begin{tabular}{p{0.18\linewidth} p{0.56\linewidth} p{0.18\linewidth}}
\toprule
Abbreviation / Symbol & Meaning & Typical units \\
\midrule
HWO & Habitable Worlds Observatory & --- \\
OS-1 & Observing Scenario~1, used here in a reduced two-roll realization & --- \\
ADI & Angular differential imaging & --- \\
RDI & Reference differential imaging & --- \\
COPP & Coronagraph post-processing branch / concept & --- \\
WFSC & Wavefront sensing and control & --- \\
LSF & Line-spread function & --- \\
NIR & Near-infrared & --- \\
$\FRN$ & Flux-ratio noise & flux ratio or ppt \\
$\WFE$ & Wavefront error & pm or nm \\
$\SNR$ & Signal-to-noise ratio & dimensionless \\
$\lam$ & Wavelength & nm or $\mu$m \\
$\lamref$ & Reference wavelength & nm or $\mu$m \\
$\Dtel$ & Telescope diameter & m \\
$\rho$ & Working angle in units of $\lam/\Dtel$ & dimensionless \\
$\IWA,\OWA$ & Inner / outer working angles & in units of $\lam/\Dtel$ \\
$\mathcal D_{\rm drv}$ & Driving-case tuple $\{\lambda_c,\Delta\lambda,\rho_{\rm obs},f_{p,\rm req},\mathrm{SNR}_{\rm req},t_{\rm alloc}\}$ & --- \\
$\mathcal B_{\rm spec,0}^{(\mathrm{OS1,ADI})}$ & Inherited broadband coronagraph products used as spectroscopy inputs & --- \\
$\tau_{\rm core}(\lambda,\rho)$ & Planet core throughput & dimensionless \\
$\etalgo$ & Algorithm throughput of the adopted extraction / post-processing chain & dimensionless \\
$\Rspec(\lambda)$ & Spectral resolving power, $\lambda/\Delta\lambda$ & dimensionless \\
$\Bspec$ & Total covered spectral bandpass & nm or $\mu$m \\
$\Nlam$ & Number of spectral bins / channels & dimensionless \\
$\Npix$ & Total detector footprint used by the extracted spectrum & pixels \\
$N_{\rm grid}$ & Number of separately tested statistics in the search bank & count \\
$\Ntrial$ & Number of independent trials, or effective count calibrated at the stated threshold & count \\
$\PFA,\PMD$ & False-alarm and missed-detection probabilities & dimensionless \\
$C_{\star,i}$ & Stellar normalization factor in spectral channel $i$ & e$^-\,{\rm s}^{-1}$ \\
$C_{p,i}$ & Planet count rate in spectral channel $i$ & e$^-\,{\rm s}^{-1}$ \\
$C_{\alpha,i}$ & Aperture count rate in channel $i$ for background $\alpha={\rm zodi}$ (local zodiacal), exozodi or thermal & e$^-\,{\rm s}^{-1}$ \\
$C_{{\rm leak},i}$ & Mean stellar leakage count rate in the same aperture in spectral channel $i$ & e$^-\,{\rm s}^{-1}$ \\
$\Sigmafp$ & Flux-ratio covariance of the extracted spectrum & flux-ratio$^2$ \\
\bottomrule
\end{tabular}
\end{table*}

\begin{table*}[!t]
\caption{Covariance, calibration, extraction and wavefront notation. $u_d$ is the unit of a detector sample, $u_s$ the unit of a delivered spectral channel (counts, count rate or calibrated flux ratio), and $u_k$ the physical unit of disturbance $x_k$.}
\label{tab:nomenclature_model}
\setlength{\tabcolsep}{4pt}
\renewcommand{\arraystretch}{1.05}
\begin{tabular}{p{0.18\linewidth} p{0.56\linewidth} p{0.20\linewidth}}
\toprule
Symbol & Meaning & Typical units \\
\midrule
$\dvec,\Sigmad$ & Detector samples and their covariance before extraction & $u_d,\ u_d^2$ \\
$\svec,\nvec,\Sigmas$ & Extracted spectrum, residual noise and extracted-spectrum covariance & $u_s,\ u_s,\ u_s^2$ \\
$\mvec$ & Processed spectral template per unit fitted amplitude $a$ & $u_s$ per unit $a$ \\
$\Sigmaph,\Sigmadet$ & Propagated shot-noise and electronics covariance blocks & $u_s^2$ \\
$\Sigmacal,\Sigmavis$ & Calibration covariance and the block from shared visit-level modes & $u_s^2$ \\
$\Sigmaspeck$ & Differential stellar-intensity covariance after reduction & $u_s^2$ \\
$\Sigmalam,\SigmaLSF$ & Covariance from wavelength-solution and line-spread errors & $u_s^2$ \\
$\Sigmafr,\Sigmaext$ & Covariance from fringing and extraction uncertainty & $u_s^2$ \\
$\Sigmaast$ & Astrophysical covariance, including sky, stellar and model errors & $u_s^2$ \\
$\Sigmastar,\Sigmaexo,\Sigmamodel$ & Covariances of stellar mismatch, exozodiacal structure and forward-model error & $u_s^2$ \\
$\Sigmaunc,\Sigmacorr$ & Uncorrelated and correlated components in a compressed representation & $u_s^2$ \\
$\Mproc,\Hextract,\Hfilt$ & Detector-space subtraction, spectral extraction and optional filtering in $L=\Hfilt\Hextract\Mproc$ & $u_s/u_d$ for $L$ \\
$K_{\rm det},K_{\rm xt}$ & Fixed detector coupling and channel cross-talk operators acting on the mean and covariance & dimensionless \\
$\Mspec$ & Pure spectroscopy-budget margin / uncertainty factor & dimensionless \\
$x_k,M_{k,v},\Delta M_k$ & Disturbance coordinate, its mean in visit $v$, and the difference of visit means & $u_k$ \\
$[V_v]_{kl},[S_v]_{kl}$ & Centered and raw second moments of coordinates $k,l$ within visit $v$ & $u_k u_l$ \\
$[\Cov(\Delta\bm M)]_{kl}$ & Covariance of the differences of the two visit means for coordinates $k,l$ & $u_k u_l$ \\
$J_k(\bm{\rho},\lambda)$ & Field Jacobian with respect to $x_k$ & field/$u_k$ \\
$N_{i,k}, N_{i,(kl)}$ & Spectral responses to $\Delta M_k$ and $[\Delta S]_{kl}$, respectively & $u_s/u_k$,\ $u_s/(u_k u_l)$ \\
$\betavec_i$ & LSF parameter vector in spectral bin $i$ & problem-dependent \\
$a_j,b_j$ & Cosine and sine quadratures of the fractional fringe response & dimensionless \\
$\mathcal R_{\rm COPP}^{\rm spec}$ & Ratio of maximum admissible disturbance RMS at fixed science performance & dimensionless \\
\bottomrule
\end{tabular}
\end{table*}

\paragraph*{Driving-case channels.}
The broadband discovery and comparison branches are centered at 500, 1000 and 1600~nm. The 800~nm channel supplies a visible continuum comparison. Oxygen and water bands at 760 and 940~nm connect the channel definition to identifiable features in terrestrial reflected light \cite{Turnbull2006Earthshine}. For the illustrative 6~m aperture and 100~mas separation, the 1600~nm channels are outside the adopted observing range. Section~\ref{sec:trades} gives the wavelength-dependent accessibility and the fixed-exposure comparison. The band centers are study choices. Relevant system-level bandpass and reconnaissance trades are discussed by Stark et al.\ and Alei et al.\ \cite{StarkEtAl2024OptimizedBandpasses,AleiEtAl2025MPEAR}.

\section{Science-facing spectroscopic metrics}
\label{sec:metrics}

The natural starting point for such a framework is the definition of the science metric itself. In imaging, one often works backward from a scalar requirement such as flux-ratio noise or exposure time. In spectroscopy, by contrast, the data product is a vector, and the relevant estimators depend explicitly on covariance weighting and nuisance-subspace projection. The purpose of this section is therefore to define the minimal estimator-level quantities that a spectroscopic budget must deliver before any discussion of instrument, calibration, or post-processing residuals can be made meaningful.

\subsection{Extracted-spectrum model}

Let the extracted spectrum at the planet location be represented by a vector
\begin{equation}
\svec = a\,\mvec + \nvec,
\label{eq:s_model}
\end{equation}
where $a$ is the amplitude of a chosen spectral template $\mvec$ (for example, a planet spectrum in flux-ratio units or
a single molecular template), and $\nvec$ is a zero-mean random vector with covariance
\begin{equation}
\Sigmas \equiv \Cov(\nvec).
\end{equation}
The template $\mvec$ may represent the full planet spectrum, a continuum-removed template, or a derivative of the
forward model with respect to a retrieval parameter.

The mean residual after calibration is denoted by $\bm b$. In the equations below $\svec$ is understood to have the modeled mean bias subtracted. A residual mean aligned with the molecular template shifts its fitted amplitude.

\subsection{Planet detection significance}

For a planet-template amplitude $a$, the generalized least-squares (GLS) / matched-filter estimator \cite{Ruffio2017MatchedFilter} is
\begin{equation}
\widehat{a} = \frac{\mvec^{\mathsf T}\Sigmas^{-1}\svec}{\mvec^{\mathsf T}\Sigmas^{-1}\mvec},
\qquad
\Var(\widehat{a}) = \left(\mvec^{\mathsf T}\Sigmas^{-1}\mvec\right)^{-1}.
\label{eq:gls_a}
\end{equation}
The corresponding spectroscopic detection significance is
\begin{equation}
\SNR_{\rm spec} = a\,\sqrt{\mvec^{\mathsf T}\Sigmas^{-1}\mvec}.
\label{eq:SNR_spec}
\end{equation}
This expression remains valid at any spectral resolution and makes the covariance, not the per-bin noise, the central
performance quantity \cite{Turyshev2026HWOErrorBudget,Ruffio2025MHRS}.

\subsection{Molecule significance with nuisance subspace projection}
\label{sec:molecule_metric}

For biosignature detection, the extracted spectrum is usually modeled as a sum of basis components,
\begin{equation}
\svec = a_0\,\mvec_0 + \sum_{j=1}^{N_{\rm mol}} a_j\,\mvec_j + \nvec,
\label{eq:basis_model}
\end{equation}
where $\mvec_0$ is a continuum or low-order nuisance basis and $\mvec_j$ are molecular templates. The Fisher matrix is
\begin{equation}
\Fmat = \Mmat^{\mathsf T}\Sigmas^{-1}\Mmat,
\qquad
\Mmat \equiv [\mvec_0\;\mvec_1\;\cdots\;\mvec_{N_{\rm mol}}],
\label{eq:Fisher}
\end{equation}
with parameter covariance $\Cov(\widehat{\avec}) = \Fmat^{-1}$. The significance of molecule $j$ is obtained either from a likelihood-ratio test or, in the linear/Gaussian limit, from the matched-filter significance of the component of $\mvec_j$ orthogonal to the nuisance subspace \cite{GrecoBrandt2016SpectralCovariance}. The key implication for the error budget is that the quantity to be allocated is not only a scalar spectral noise floor, but the full covariance of residual starlight projected onto the molecular template space.

For $Q=\Sigmas^{-1}$ and a full-rank nuisance basis $U$, the residual precision is

\begin{equation}
Q_\perp=Q-QU(U\T QU)^{-1}U\T Q .
\label{eq:qperp}
\end{equation}
Replacing $Q$ by $Q_\perp$ in the numerator, denominator and information in Eq.~\eqref{eq:gls_a} fits the nuisance amplitudes simultaneously. The identifiable molecular information is $I_a=\mvec\T Q_\perp\mvec$. The bias from a remaining mean error $\delta\bm b$ is $\mvec\T Q_\perp\delta\bm b/I_a$. With multiple templates, including overlapping molecules, use the joint design matrix $X$ and inspect the rank and conditioning of $X\T QX$.

\subsection{Nonlinear atmospheric parameters}
Let $\bm\mu(\bm\theta)$ be the processed atmospheric forward spectrum and let $\Sigma(\bm\theta)$ include signal-dependent noise. For a Gaussian likelihood the local Fisher matrix is
\begin{equation}
F_{ij}=\bm\mu_{,i}\T\Sigma^{-1}\bm\mu_{,j}
+\tfrac12\Tr\!\left(\Sigma^{-1}\Sigma_{,i}\Sigma^{-1}\Sigma_{,j}\right).
\label{eq:fisher}
\end{equation}
Derivatives are evaluated at a stated atmosphere after spectral convolution and processing. The second term vanishes for fixed covariance. With priors included as local curvature, marginalize cloud, surface, radius and calibration parameters via the Schur complement before quoting an abundance precision. Saturated bands, priors at a boundary and multimodal atmospheres can invalidate a local error bar. The oxygen experiment below estimates the amplitude of a prescribed band. Quantitative abundance forecasts require an atmospheric forward model and likelihood or posterior tests \cite{Wolff2026Correlated,Wang2026Correlated}.

\subsection{Detection thresholds, template banks, and empirical null calibration}
\label{sec:false_alarm_spec}

The matched-filter significance in Eq.~(\ref{eq:SNR_spec}) is a necessary performance metric, but by itself it does not
define a project-level detection requirement. A complete spectroscopic closure must also specify the threshold required
to control false alarms over the full search and template bank, together with the corresponding missed-detection
fraction under the planet-present hypothesis.

Let $z$ denote a whitened detection statistic under the null hypothesis. If the null distribution were exactly Gaussian
with unit variance, the single-trial false-alarm probability for a threshold $z_{\rm th}$ would be \cite{Mawet2014SmallSampleStats}
\begin{equation}
{\PFA}_1(z_{\rm th})
=
\frac{1}{2}\,\erfc\!\left(\frac{z_{\rm th}}{\sqrt{2}}\right).
\label{eq:PFA1_spec}
\end{equation}
For $N_{\rm trial}$ mutually independent tests with a common single-trial false-alarm probability, the family-wise probability is
\begin{equation}
{\PFA}_{\rm tot}
=
1-(1-{\PFA}_1)^{N_{\rm trial}}
\simeq
N_{\rm trial}\,{\PFA}_1
\qquad
(N_{\rm trial}{\PFA}_1\ll 1).
\label{eq:PFA_tot_spec}
\end{equation}

For a rectangular spectroscopic search bank, the number of statistics actually tested is
\begin{equation}
N_{\rm grid}=N_{\rm pos}\,N_{\rm temp}\,N_{\rm RV}\,N_{\rm obs},
\label{eq:Ntrial_spec}
\end{equation}
where the first three factors count tested positions, templates and Doppler shifts. $N_{\rm obs}$ counts separately searched visit or roll products. For any number of visits or rolls combined into a single statistic per position, template and velocity, $N_{\rm obs}=1$. For independent tests with the same single-trial null, $N_{\rm trial}=N_{\rm grid}$ in Eq.~\eqref{eq:PFA_tot_spec}. Overlapping templates, nearby positions and reused exposures correlate the tests. For such a bank, calibrate the null distribution of the maximum over the actual search. If an effective trial count is reported, specify the threshold at which it reproduces that distribution.

For a unit-variance Gaussian statistic under the alternative with true mean $\mu$, the missed-detection probability is
\begin{equation}
\PMD = \Phi(z_{\rm th}-\mu),
\label{eq:PMD_spec}
\end{equation}
so a design-point requirement on the mean spectroscopic significance is
\begin{equation}
\SNR_{{\rm spec,req}}
=
z_{\rm th}+\Phi^{-1}(1-{\PMD}_{\rm req}).
\label{eq:SNRreq_spec}
\end{equation}

In practice, the null distribution should not be assumed Gaussian without verification. The recommended HWO closure is
therefore to calibrate the operational threshold empirically in whitened template space using the statistic
\begin{equation}
z_{\rm op}
\equiv
\frac{
\mvec^{\mathsf T}\Sigmas^{-1}\svec_{\rm off}
}{
\sqrt{\mvec^{\mathsf T}\Sigmas^{-1}\mvec}
},
\label{eq:z_off}
\end{equation}
where $\svec_{\rm off}$ denotes an extracted off-source spectrum evaluated at a location with no astrophysical signal. The empirical survival function $\widehat{\PFA}(z)$ should then be estimated directly from calibration data, simulations, or injection-recovery ensembles. Report $\Sigmas$, the tested bank, and its empirical calibration at the specified false-alarm probability.

When the alternative standard deviation is $\sigma_1$ in null units, use $\Phi[(z_{\rm th}-\mu_1)/\sigma_1]$. A molecular null includes the planet continuum and any untargeted species.

\subsection{Spectroscopic equivalent of FRN}
\label{sec:spectro_frn}

For compatibility with imaging-oriented tools, it is useful to define the flux-ratio covariance
\begin{equation}
\Sigma_{f_p} \equiv \Cov\!\left[\widehat{\bm f}_p\right].
\label{eq:Sigma_fp_def}
\end{equation}
Diagonal elements $[\Sigma_{f_p}]_{ii}^{1/2}$ may be viewed as per-channel spectroscopic FRN, but the physically
meaningful quantity for detection and retrieval is the full matrix $\Sigma_{f_p}$, not just its diagonal.

\section{Measurement model from detector samples to extracted spectrum}
\label{sec:measurement_model}

Let $\dvec$ denote the calibrated detector-space data vector assembled from spatial pixels, spectral channels, and,
when relevant, multiple exposures or roll angles. The extracted planet spectrum is treated as the output of a sequence
of linear, or locally linearized, transformations:
\begin{equation}
\svec = \Hfilt\,\Hextract\,\Mproc\,\dvec.
\label{eq:operator_chain}
\end{equation}
Here and below $L=\Hfilt\Hextract\Mproc$ is the full reduction, and $R$ maps an intrinsic spectrum into detector samples.
This factorization is useful because it separates three logically distinct stages of the spectroscopic pipeline. The
operator $\Mproc$ represents the suppression and differencing steps that act directly on the detector- or cube-level
data, such as reference subtraction, roll subtraction, PCA/KLIP-like residual modeling, or forward-model fitting. The
operator $\Hextract$ maps the processed detector samples into an extracted spectrum at the candidate planet location
and therefore encodes the spectral-extraction strategy itself \cite{Horne1986OptimalExtraction, BoltonSchlegel2010SpectroPerfectionism}. Finally, $\Hfilt$ represents any deliberate filtering or
nuisance-subspace projection applied after extraction, such as continuum removal or high-pass filtering. Written in
this form, the measurement model makes explicit that throughput loss, spectral distortion, and covariance suppression
are not purely optical quantities; they are properties of the full analysis chain. This distinction is essential for HWO,
where the same raw observation may support very different spectroscopic performance depending on whether the adopted
pipeline emphasizes continuum retention, aggressive correlated-noise suppression, or template-matched extraction.

\subsection{Processed template and algorithm throughput}

If $\mvec_0$ is the intrinsic planet spectrum in detector space, then the processed spectroscopic template is
\begin{equation}
\mvec = \Hfilt\,\Hextract\,\Mproc\,\mvec_0.
\label{eq:processed_template}
\end{equation}
The resulting template amplitude can be summarized by an algorithm throughput $\etalgo$, but in spectroscopy this is generally wavelength dependent and pipeline dependent. Forward-modeled matched filters are preferable whenever
self-subtraction or spectral distortion is significant, because they account for PSF/spectral deformation introduced by the subtraction operator \cite{Ruffio2017MatchedFilter}.

For a photon spectral irradiance $F_\star$ at the entrance pupil, define an unocculted stellar normalization
\begin{equation}
 C_{\star,i}=A_{\rm col}\int_{\Delta\lambda_i}
 F_\star(\lambda)\,T_{\rm sys}(\lambda)\,{\rm QE}(\lambda)\,\dd\lambda .
\label{eq:cstar}
\end{equation}
$T_{\rm sys}$ includes common telescope, instrument and disperser transmissions. The quantum efficiency converts incident photons into electrons. The off-axis fraction entering the chosen core is $\tau_{\rm core}$, defined relative to this common throughput. For constant bin quantities the planet's pre-subtraction count rate there is $C_{p,i}=C_{\star,i}\tau_{{\rm core},i} f_{p,i}$. Include any planet attenuation by the reduction in $L$ or its calibrated scalar equivalent $\eta_{{\rm alg},i}$ once. When channels are effectively unmixed, counts divided by $g_i=t_{\rm sci}C_{\star,i}\tau_{{\rm core},i}\eta_{{\rm alg},i}$ give flux ratio, and $\Sigma_{f_p}=\mathrm{diag}(g_i^{-1})\Sigmas\mathrm{diag}(g_i^{-1})$. Otherwise deliver $LR$ and compare forward-modeled spectra on the retained subspace. Dividing by a per-channel throughput cannot undo a removed continuum.

We define aperture-integrated leakage $\ell_i=C_{{\rm leak},i}/C_{\star,i}$. In this convention $\ell_i=C_{{\rm coh},i}+C_{{\rm inc,stat},i}$ for the coherent stellar intensity and any stationary, mutually incoherent stellar leakage in the same aperture. If an input contrast is given per pixel relative to the peak of a reference point-spread function (PSF), first integrate the reference-scaled counts over the specified aperture and divide by the total unocculted stellar normalization. An additional stellar throughput $\tau_s$ would only be needed to convert an upstream normalization to this one. A reported leakage floor in equivalent planet-flux units must state its divisor, e.g.\ $\zeta_{\rm floor}=\ell_{\rm resid}/(\tau_{\rm core}\eta_{\rm alg})$ for a mean residual in the scalar convention. A mean residual, the RMS of contrast changes $C_{\rm stab}$, and $\sqrt{[\Sigma_{\rm speck}]_{ii}}$ describe different quantities. The last follows from the response and flux normalization of the actual estimator. Section~\ref{sec:worked} states its equivalent planet-flux normalization explicitly.

\subsection{Roll differencing and conditional shot noise}
Conditional on the illumination history, independent ideal detector samples have Poisson variance equal to their expected counts. The law of total covariance gives
\begin{equation}
 \Sigmad=\mathbb E_{\!x}\!\left[\Cov(\dvec\mid x)\right]
       +\Cov_{\!x}\!\left(\mathbb E[\dvec\mid x]\right).
\label{eq:total_cov}
\end{equation}
Mean stellar leakage contributes shot noise in the first term. Differential variations of its intensity contribute to the second. Both are present when a mean reference subtracts cleanly.

For one planet aperture minus the mean of $n-1$ independent, planet-free, equal-exposure reference apertures, each with the same background variance $B$, the additive variance is $\alpha_n B$, with $\alpha_n=1+1/(n-1)$. For disjoint raw bins, exposure $t$, and $N_f$ readouts per roll, an illustrative electron-count variance is
\begin{equation}
 V_i=t C_{p,i}+\alpha_n\left[t(C_{{\rm leak},i}+C_{{\rm zodi},i}+C_{{\rm exozodi},i}
       +C_{{\rm thermal},i}+D_i)+N_f(c_i+r_i^2)\right].
\label{eq:adi}
\end{equation}
$D_i$ is aperture dark rate, $c_i$ is mean clock-induced charge (CIC) per aperture per frame in the Poisson limit, and $r_i^2$ is aperture read variance per frame. Apply $\alpha_n$ to every independent term present in the reference, including electronic variance under these assumptions \cite{Ruffio2025MHRS,Stark2019YieldLandscape}. For unequal exposures, shared references, overlapping planet images or nonuniform backgrounds, form the signed weights and propagate the full raw covariance through $L$. The Poisson calculation uses the photon rates before reduction.

\subsection{Separating physical processing, continuum filtering, and pure margin}
\label{sec:processing_margin_split}

A spectroscopic budget must distinguish three logically different operations that are often conflated in practice.
The first is the \emph{physical} transmission of residual covariance through the adopted post-processing pipeline.
The second is any \emph{intentional} filtering or nuisance-subspace projection applied after extraction, such as
continuum removal or high-pass filtering. The third is the introduction of \emph{pure requirement margin} used
for systems budgeting. These operations are mathematically similar in that they all modify the covariance seen
by the final estimator, but they are conceptually different and must be kept separate if the budget is to remain
reviewable.

Let $\dvec$ stack detector samples over rolls, pixels and wavelengths. Denote the physical subtraction by $\Mproc$, extraction by $\Hextract$, and optional spectral filtering by $\Hfilt$. For fixed operators the total reduction $L=\Hfilt\Hextract\Mproc$ gives
\begin{equation}
\svec=L\dvec,\qquad \bm\mu_s=L\bm\mu_d,\qquad \Sigmas=L\Sigmad L\T .
\label{eq:measurement}
\end{equation}
If a response $R$ maps an intrinsic spectrum to detector samples, the science template is $LR\mvec_0$. Weighted extraction and interpolation may correlate channels even when the raw electron counts are independent. An overlapping line-spread function (LSF) mixes the incident signal and can require such an extraction \cite{Horne1986OptimalExtraction,BoltonSchlegel2010SpectroPerfectionism}. Data-adaptive operators require either the derivative of the full reduction or pipeline injection and recovery. Applying a second scalar suppression to Eq.~\eqref{eq:measurement} would also suppress photon and read noise without specifying a physical operation. A project may report a separate allocation margin $m_{\rm marg}\geq1$, e.g.\ $\Sigma_{\rm budget}=m_{\rm marg}^2\Sigma_{\rm phys}$. Detection probabilities require the physical or empirically calibrated distribution.

\subsection{Baseline ADI branch and alternate COPP concepts}
\label{sec:COPP_spec}

For the baseline spectroscopy budget we take
\begin{equation}
\Mproc_{\rm base}=\Mproc_{\rm ADI},
\label{eq:M_ADI_base_spec}
\end{equation}
representing the two-roll science differential of OS-1 \cite{Marois2006ADI, SoummerEtAl2012KLIP, Pueyo2016FMKLIP}. Alternate post-processing concepts are represented as
\begin{equation}
\Mproc=\Mproc_{\rm COPP}\,\Mproc_{\rm ADI},
\qquad
\Mproc_{\rm COPP}\in\{\bm I,\Mproc_{\rm spec},\Mproc_{\rm alt}\},
\label{eq:M_COPP_spec}
\end{equation}
where $\Mproc_{\rm spec}$ denotes a spectral-postprocessing branch and $\Mproc_{\rm alt}$ any other COPP concept.

The resulting covariance and template are
\begin{equation}
\Sigmas^{(\rm ADI+COPP)}
=
\Hfilt\Hextract\Mproc_{\rm COPP}\Mproc_{\rm ADI}\,\Sigmad\,
\Mproc_{\rm ADI}^{\mathsf T}\Mproc_{\rm COPP}^{\mathsf T}\Hextract^{\mathsf T}\Hfilt^{\mathsf T},
\label{eq:Sigma_COPP_spec}
\end{equation}
\begin{equation}
\mvec^{(\rm ADI+COPP)}
=
\Hfilt\Hextract\Mproc_{\rm COPP}\Mproc_{\rm ADI}\,\mvec_0.
\label{eq:m_COPP_spec}
\end{equation}

Let $s$ be the RMS amplitude of a specified physical disturbance, with fixed mode shape, normalized temporal spectrum and cross-visit correlations. For reduction $b$, let $s_{\max,b}$ be the largest amplitude compatible with the required molecular detection power at the specified family-wise false-alarm probability. Compare reductions at the same target, integration time, search bank and nuisance model, recomputing each reduction's throughput, leakage shot noise, differential covariance and detection threshold. The stability-relaxation factor is
\begin{equation}
\mathcal R_{\rm COPP}^{\rm spec}
\equiv \frac{s_{\max,\rm alt}}{s_{\max,\rm ADI}} .
\label{eq:R_COPP_spec}
\end{equation}
A value above unity means the alternate reduction tolerates a larger RMS disturbance for that science measurement.

\paragraph*{Status of the COPP branch.}
The present paper closes the bookkeeping and estimator-level formalism for alternate COPP concepts, but it does not by itself demonstrate a realized stability relaxation for any particular spectral-postprocessing implementation. In project use, claims of $\mathcal R_{\rm COPP}^{\rm spec}>1$ should therefore be supported by an explicit pipeline definition, injection/recovery tests, and covariance validation for the adopted observing sequence, channel set, and template space.

\section{Covariance taxonomy for HWO spectroscopy}
\label{sec:cov_taxonomy}

Table~\ref{tab:covariance_branches} lists the physical drivers. The covariance of the extracted spectrum is the central systems quantity in the present framework, but that covariance is not monolithic. Different residual terms arise from different physical mechanisms, scale differently with spectral resolution and observing cadence, and propagate differently through calibration and extraction. It is therefore neither sufficient nor especially informative to refer to a single “spectroscopic noise floor.” A useful error budget must instead decompose the total covariance into physically meaningful branches that can be modeled, allocated, validated, and---where appropriate---compressed into reduced products for downstream tools.

For a linearized model with centered innovations $\epsilon$ and joint nuisance state $\xi$, write the extracted residual as $A\epsilon+G\delta\xi$. Its covariance is
\begin{equation}
 \Sigma_s=A K_\epsilon A\T+G K_\xi G\T+
 A K_{\epsilon\xi}G\T+G K_{\xi\epsilon} A\T .
\label{eq:ledger}
\end{equation}
Conditional centered Poisson innovations have zero cross-covariance with their conditional mean by construction. Higher-order optical terms can be evaluated using Eq.~\eqref{eq:speck}. Assign each physical driver once, with responses to all affected subsystems. For example, if focus $x$ changes both the speckles and LSF, the contribution is $(g_{\rm speck}+g_{\rm LSF})\Var(x)(g_{\rm speck}+g_{\rm LSF})\T$. Independent calibration parameters have separate blocks. Common flat or visit drifts belong to the joint calibration matrix across all rolls. Fixed cross-talk belongs to $A$ or $G$. This construction preserves cross terms and positive semidefiniteness.

Include astrophysical count fluctuations from local zodiacal and exozodiacal light in the photon innovations. Put uncertainty in their mean surface brightness, morphology and time dependence into a separate sky-state block and propagate it through the spatio-spectral extraction. Stellar reference mismatch, unresolved background objects, starspots, and atmospheric forward-model errors can be described by basis spectra with measured or assumed coefficient covariance. Fit persistent interlopers or model their mean bias explicitly. Label which nuisance spectra are fitted and which are marginalized.

\begin{table*}[t]
\caption{Recommended covariance decomposition for an HWO spectroscopic error budget.}
\label{tab:covariance_branches}
\begin{ruledtabular}
\begin{tabular}{p{0.27\textwidth} cp{0.64\textwidth}}
Term & Symbol & Physical origin / comment \\
\hline
Photon \& astrophysical shot noise & $\Sigmaph$ & Planet, stellar leakage, local zodi, exozodi, dark backgrounds. \\
Detector / electronics noise & $\Sigmadet$ & Read variance and response calibration. Count dark and CIC shot fluctuations once in the count model. \\
Calibration residuals & $\Sigmacal$ & Flat/gain/background residuals, color calibration, throughput model mismatch. \\
Residual stellar covariance & $\Sigmaspeck$ & Chromatic residual starlight after subtraction; may dominate low-$R$ molecule detection. \\
Wavelength solution & $\Sigmalam$ & Drift or uncertainty in channel centers, dispersion map, order stitching. \\
LSF / line-spread variability & $\SigmaLSF$ & Width, asymmetry, intra-channel profile changes, focus drift. \\
Fixed cross-talk & $K_{\rm xt}$ & Apply spectral and spatial mixing to the signal and its covariance. \\
Fringing / etalon terms & $\Sigmafr$ & Quasi-periodic spectral covariance from thin films or optical cavities. \\
Extraction residuals & $\Sigmaext$ & Optimal extraction model error, aperture mismatch, PSF-shape mismatch. \\
Astrophysical confusion & $\Sigmaast$ & Exozodiacal structure, background objects, stellar spectral mismatch in differential subtraction. \\
\end{tabular}
\end{ruledtabular}
\end{table*}

\subsection{Uncorrelated versus correlated decomposition with branch-specific kernels}
\label{sec:uncorr_corr}

For exploratory trades it is useful to decompose
\begin{equation}
\Sigmas = \Sigmaunc + \Sigmacorr,
\label{eq:uncorr_corr_new}
\end{equation}

Here the correlated component includes its own diagonal variance. $\Sigmaunc$ and all correlated modes are alternate representations of the same physical budget. The sum of independent positive-semidefinite components is valid only when their driving coefficients are independent or when the cross terms have been included explicitly.

A convenient compressed representation for each branch $b$ is
\begin{equation}
[\bm\Sigma_b]_{ij}
=
\sigma_{b,i}\,\sigma_{b,j}\,
K_b(\lambda_i,\lambda_j;\Lambda_b,\bm\theta_b),
\label{eq:Sigma_branch_kernel}
\end{equation}
where $\sigma_{b,i}$ is the channel-dependent branch amplitude, $\Lambda_b$ is a characteristic correlation
scale, and $\bm\theta_b$ are any additional branch-specific shape parameters.

For example, Ruffio et al.\ use a Gaussian speckle kernel \cite{Ruffio2025MHRS}. Related compressed forms include
\begin{align}
K_{\rm speck}(\lambda_i,\lambda_j)
&=
\exp\!\Big[
-\frac{(\lambda_i-\lambda_j)^2}{2\Lambda_{\rm speck}^2}
\Big],
\label{eq:K_speck}
\\[3pt]
K_{\rm fringe}(k_i,k_j)&=\cos[2\pi d(k_i-k_j)]\exp[-|k_i-k_j|/L_k],\qquad k_i=1/\lambda_i,
\label{eq:K_fringe}\\[3pt]
K_{\rm ext}(\lambda_i,\lambda_j)
&=
\exp\!\Big[-\frac{|\lambda_i-\lambda_j|}{L_{\rm ext}}\Big],
\label{eq:K_ext}
\\[3pt]
K_{\star}(\lambda_i,\lambda_j)
&=
\sum_{r=0}^{N_c} u_r(\lambda_i)\,u_r(\lambda_j),
\label{eq:K_star_lowrank}
\end{align}
where the last expression models stellar/template mismatch as a low-rank subspace.

The kernel amplitudes and correlation lengths are fitted within a specified reduction. In the fringe expression, $d$ is optical path difference and $L_k$ is a coherence scale in wavenumber. A single additive variance per detector channel can represent independent shot noise before resampling. Resampling can make its contribution correlated in the extracted spectrum.

This branch-by-branch representation is especially important for HWO because different sources of correlated noise do not merely differ in amplitude; they differ in mathematical structure \cite{Landman2023TradeoffsIFS,GrecoBrandt2016SpectralCovariance,Ruffio2025MHRS}. Low-order chromatic speckles are typically expected to produce smooth covariance on scales tied to PSF magnification and wavefront drift. Fringing, by contrast,
can generate oscillatory covariance with characteristic periods set by optical thicknesses. Extraction and cube-
reconstruction residuals often produce short-range covariance linked to the local structure of the reconstruction
kernel, while stellar mismatch is naturally low rank because it is well represented by a small number of spectral basis
modes. These differences matter because they project very differently onto molecular templates. Two covariance branches
with the same diagonal amplitude can have dramatically different consequences for molecule detectability depending on
their correlation structure. For exploratory trades, a single compressed surrogate may still be useful; for project
closure, however, HWO spectroscopy must preserve the physical identity of the dominant correlated-noise branches.

\subsection{Astrophysical covariance branch for reflected-light HWO spectroscopy}
\label{sec:astro_cov}

For mutually independent astrophysical nuisance blocks, the corresponding component of Eq.~\eqref{eq:ledger} is

\begin{equation}
\Sigmaast
=
\Sigmaexo
+
\Sigmazodi
+
\Sigmastar
+
\Sigmamodel,
\label{eq:Sigmaastro_split}
\end{equation}
where the sub-terms represent exozodiacal spatial-structure residuals, local-zodiacal model error,
stellar spectral/temporal mismatch, and forward-model mismatch, respectively.

\subsubsection{Exozodiacal spatial-structure residuals.}
If a structured exozodiacal brightness field $z(\bm\rho,\lambda)$ is imperfectly removed by a
spatio-spectral extraction operator, the residual in channel $i$ is
\begin{equation}
\delta s_i^{\rm exo}
=
\sum_q w_{iq}\,\delta z_q,
\label{eq:exo_residual}
\end{equation}
with covariance
\begin{equation}
[\Sigmaexo]_{ij}
=
\sum_{q,r}
w_{iq}\,w_{jr}\,\Cov(\delta z_q,\delta z_r).
\label{eq:Sigma_exo}
\end{equation}

\subsubsection{Stellar spectral mismatch and temporal variability.}
For RDI or reference-star subtraction, let the stellar mismatch be parameterized by nuisance coefficients
$\theta_r$ multiplying basis vectors $u_r(\lambda)$:
\begin{equation}
\delta s_i^\star
=
\sum_{r}
u_r(\lambda_i)\,\delta\theta_r.
\label{eq:stellar_basis}
\end{equation}
Then
\begin{equation}
[\Sigmastar]_{ij}
=
\sum_{r,t}
u_r(\lambda_i)\,u_t(\lambda_j)\,\Cov(\delta\theta_r,\delta\theta_t).
\label{eq:Sigma_star}
\end{equation}
This branch can represent chromatic stellar mismatch, line-depth variability, or low-rank residuals
from spots/faculae and other temporal stellar effects.

\subsubsection{Forward-model mismatch.}
If the atmospheric forward model or template set is itself uncertain,
\begin{equation}
\delta \svec^{\rm model}
=
\sum_r
\frac{\partial \mvec}{\partial \theta_r}\,\delta\theta_r^{\rm model},
\label{eq:model_residual}
\end{equation}
then
\begin{equation}
\Sigmamodel
=
\sum_{r,t}
\frac{\partial \mvec}{\partial \theta_r}
\frac{\partial \mvec^{\mathsf T}}{\partial \theta_t}
\Cov(\delta\theta_r^{\rm model},\delta\theta_t^{\rm model}).
\label{eq:Sigma_model}
\end{equation}

Astrophysical residuals should therefore not be carried as a single scalar reserve. They are part of the same covariance budget that sets planet and molecule detectability.

\paragraph{Planet variability across visits.}
A rotating, cloudy planet can change its continuum and band depths as the illuminated hemisphere changes. Write the visit spectrum as $p_v=\bar p+B_{\rm var}c_v$, where $B_{\rm var}$ contains plausible spectral variations and $c_v$ their time-dependent coefficients. Propagate each $R_v p_v$ with the ephemeris and roll-specific extraction. A deterministic phase or surface model changes the mean. Residual variability with a calibrated temporal covariance adds a joint spectral and visit term, including correlations between the continuum and bands. Fitting a common, static spectrum to different hemispheres can bias the inferred molecular amplitude \cite{EarthBands2011}. The oxygen example fixes the spectrum over the observation.

\section{Residual-starlight covariance from coronagraph disturbances}
\label{sec:speckle_covariance}

The formal covariance taxonomy of Sec.~\ref{sec:cov_taxonomy} becomes predictive only when the dominant optical branch, namely residual stellar covariance, is tied back to physically actionable observatory disturbances. For HWO, that mapping should be inherited from the same integrated coronagraph modeling and stability machinery used in the disturbance-to-FRN framework \cite{Nemati2023RomanErrorBudget, NematiStahl2024HWOErrorBudgetRoman}. The spectroscopy-specific task is not to redefine that machinery, but to project its
wavelength-dependent residuals into the extracted-spectrum space relevant for molecular inference. The Jacobian-based
construction below provides that bridge.

\subsection{WFSC residual states in mean and variance coordinates}
\label{sec:wfsc_states_spec}

For spectroscopy the relevant WFSC outputs are not adequately summarized by a single RMS WFE number. For each controlled disturbance coordinate $x_k(t)$ and each calibrated visit $v\in\{A,B\}$, we define
\begin{equation}
M_{k,v}\equiv \frac{1}{T}\int_v x_k(t)\,dt,
\qquad
V_{k,v}\equiv \frac{1}{T}\int_v \big[x_k(t)-M_{k,v}\big]^2\,dt,
\label{eq:MV_spec}
\end{equation}
together with the inter-visit differences
\begin{equation}
\Delta M_k \equiv M_{k,A}-M_{k,B},
\qquad
\Delta V_k \equiv V_{k,A}-V_{k,B}.
\label{eq:dMV_spec}
\end{equation}

\subsection{Field, intensity, and visit coordinates}
At a detector location and wavelength let the complex field after wavefront sensing and control (WFSC) be $E(t)=E_0+\sum_k J_k x_k(t)$, where real $x_k$ are residual disturbance coordinates and $J_k=\partial E/\partial x_k$. For the locally affine field,
\begin{align}
 |E(t)|^2&=|E_0|^2+\bm h\T\bm x(t)+\bm x(t)\T B\,\bm x(t), \\
 h_k&=2\Re(E_0^*J_k),\qquad B_{kl}=\Re(J_k^*J_l).
\label{eq:field}
\end{align}
A field that is measurably nonlinear over the disturbance range also requires field Hessians or optical propagation. In a deep dark hole $E_0$ may be small enough for the quadratic term to dominate.

Use normalized exposure weights $w_{vn}$ for time sample $n$ in visit $v$. Define $\bm M_v=\sum_n w_{vn}\bm x_n$ and $V_v=\sum_n w_{vn}(\bm x_n-\bm M_v)(\bm x_n-\bm M_v)\T$. The integrated quadratic coordinate is the \emph{raw} second moment $S_v=V_v+\bm M_v\bm M_v\T$. For a common optical response between visits, the differential intensity is
\begin{equation}
 \Delta \bar I=\bm h\T\Delta\bm M + \Tr(B\,\Delta S).
\label{eq:delta_intensity}
\end{equation}
Thus the coefficient of a scalar variance change is $|J_k|^2$ and that of a distinct off-diagonal covariance $V_{kl}$ is $2B_{kl}$. At a common mean $\bm M_\circ$ the linear response to a mean change is $\bm h+2B\bm M_\circ$. The difference in mean squares must also be retained when the common-mean linearization fails. Sum the coefficients over spatial samples with their signed extraction weights to form the spectral response. When the response differs between rolls, evaluate each visit separately before applying the signs. A shared focus fluctuation can contribute both to leakage in this equation and to a change in spectral resolution.

\subsection{Temporal moments with explicit sampling}
For a stationary real vector process let $S_x^{(1)}(f)$ denote its one-sided cross-spectral-density matrix in coordinate products per Hz. With the Fourier convention $\exp(2\pi i f\tau)$, the lag covariance is $K(\tau)=\Re\int_0^\infty S_x^{(1)}(f)\exp(2\pi i f\tau)\,\dd f$. For equal rectangular visits of duration $T$ with center-to-center separation $\Delta t$,
\begin{equation}
 \Cov(\Delta\bm M)
 =\Re\int_0^\infty 4\sin^2(\pi f\Delta t)
 \left[\frac{\sin(\pi f T)}{\pi f T}\right]^2 S_x^{(1)}(f)\,\dd f .
\label{eq:psd}
\end{equation}
Unequal windows, dead time and sampling change the window transfer function. For the two-sided convention integrate over both signs using the two-sided density. Discrete sampling uses the spectrum of the sampled process, including aliasing when appropriate.

A power spectrum fixes second-order statistics. To predict covariances involving visit variances we also need a probability model or measured higher moments. For Gaussian disturbances, stack all times and modes into $X\sim{\cal N}(\mu,K)$, with entries of $K$ obtained from $K(\tau)$. Each selected visit mean is a linear form $u\T X$. For a scalar mode, a centered visit variance is $X\T A_v X$ with $A_v=\mathrm{diag}(w_v)-w_v w_v\T$ embedded at the correct times and coordinate. A raw second moment uses $\mathrm{diag}(w_v)$. Symmetrized cross-mode blocks give visit cross-covariances. Set $A=A_1-A_2$ and use the corresponding signed $u$ for visit differences. For symmetric $A,B$ the Gaussian moments are
\begin{align}
 \mathbb E[X\T A X]&=\Tr(AK)+\mu\T A\mu,\\
 \Cov(u\T X,X\T A X)&=2u\T K A\mu,\\
 \Cov(X\T A X,X\T B X)&=2\Tr(AKBK)+4\mu\T A K B\mu .
\label{eq:gaussmoments}
\end{align}
These identities give $\Sigma_{\Delta V}$ and $\Sigma_{\Delta M,\Delta V}$, as well as the $\Delta(\bm M\bm M\T)$ terms in Eq.~\eqref{eq:delta_intensity}. For a zero-mean Gaussian process linear and quadratic forms have zero cross-covariance. They need not be independent. Skewness, intermittency and changing control states require measured third and fourth moments, conditional models, or ensembles drawn from a time-domain simulator.

Stack $\Delta M_k$ and the independent entries $[\Delta S]_{kl}$ ($k\leq l$) into $z$. In the spectral response matrix $N$, the column indexed by $(kl)$ includes the factor of two for $k<l$ from Eq.~\eqref{eq:delta_intensity}. A cross-block covariance $\Cov(\Delta M_k,[\Delta S]_{lm})$ has units $u_k u_l u_m$. A quadratic-block covariance $\Cov([\Delta S]_{kl},[\Delta S]_{mn})$ has units $u_k u_l u_m u_n$. With the response units in Table~\ref{tab:nomenclature_model}, every term in the propagated covariance has units $u_s^2$. The bias and covariance of residual starlight are
\begin{equation}
 \bm b_{\rm speck}=N\,\mathbb E[z],\qquad \Sigmaspeck=N\Cov(z)N\T .
\label{eq:speck}
\end{equation}
Rows of $N$ include wavelength-dependent spatial weights and flux normalization. Equations~\eqref{eq:field}--\eqref{eq:speck} specify the additional information needed to convert a stability requirement to spectroscopic FRN. A single $C_{\rm stab}$ at each wavelength supplies neither spatial overlap nor the sign of correlations between wavelengths.

\paragraph*{Implication for spectroscopy.}
The role of Eqs.~\eqref{eq:field}--\eqref{eq:speck} is to show that the dominant optical
covariance branch in spectroscopy is not an empirical add-on, but the direct projection of observatory disturbance
statistics into the extracted-spectrum space. This is the key systems connection between the coronagraph stability
problem and the biosignature inference problem. Once the wavelength-dependent Jacobians and visit-level disturbance
covariance are known, the corresponding spectral covariance follows without any need to impose an ad hoc correlation
kernel. In that sense, spectroscopy inherits its most important covariance branch directly from the same disturbance-to-
science chain that governs imaging performance, but projected into a different estimator space.

\section{Spectroscopy-specific calibration branches}
\label{sec:spec_cal}

The branches developed in this section differ from residual speckles in an important way: they are not primarily
disturbance-to-field terms, but calibration-to-spectrum terms. In other words, they arise because the extracted
spectrum is not only contaminated by residual starlight, but also interpreted through imperfect instrumental models.
For spectroscopy, these branches are first-order science drivers in their own right. Wavelength misregistration can
shift narrow lines or bias band edges; LSF variability can distort both resolved and unresolved features; extraction
residuals can introduce local spectral mixing; and fringing can generate long-range, quasi-periodic covariance that is
difficult to distinguish from broad molecular structure if left unmodeled. A complete HWO spectroscopic budget must
therefore carry these calibration branches explicitly, rather than absorbing them into generic detector or margin
terms.

\subsection{Propagation of shared and signal-dependent errors}
A detector-space model for visit $v$ has mean $\mu_v(a,\xi)=R_v(\xi)[a\,p_v+\ell_v+b_v]+d_v(\xi)$, where $p_v,\ell_v,b_v$ are compatible input representations of planet, stellar leakage and backgrounds, $\xi$ collects calibration parameters, and $d_v$ represents additive detector offsets. Use separate responses when the sources illuminate different parts of the instrument. Let $L_v$ give each visit's signed weight. To first order, an extracted calibration perturbation is
\begin{equation}
 \delta s=\sum_v L_v\,\frac{\partial\mu_v}{\partial\xi}\,\delta\xi
       +\sum_v (\delta L_v)\mu_v \equiv G(a)\,\delta\xi.
\label{eq:Gcal}
\end{equation}
The first sum differentiates the total illumination at the point where the calibration acts. For instance a wavelength drift on the stellar spectrum can leave a line-shaped residual even without a planet. A static common error cancels on identical, oppositely weighted leakage spectra. A drift between rolls, a change in the speckle intensity, or unequal weights defeats that cancellation.

For $G(a)=G_0+aG_p$ and $K_\xi=\Cov(\delta\xi)$, the propagated covariance is
\begin{align}
 \Sigma_{\rm cal}(a)&=G_0K_\xi G_0\T
 +a(G_0K_\xi G_p\T+G_pK_\xi G_0\T)+a^2G_pK_\xi G_p\T .
\label{eq:calA}
\end{align}
Planet-only multiplicative calibration vanishes under a planet-free null. Terms acting on leakage or backgrounds can remain. Under a molecular null, keep calibration on the continuum planet and set the molecular amplitude to zero. A nonzero mean or an unmodeled fixed response contributes $G\,\mathbb E[\delta\xi]$ or a deterministic bias. If model parameters are fitted jointly, remove their prior-predictive covariance from the residual budget to avoid marginalizing the same freedom twice.

\subsection{Wavelength-solution errors: shift, stretch, and local distortion}
\label{sec:wavelength_solution}

In the following per-visit equations $\mu_i$ denotes the total illuminated, convolved bin mean before applying the signed roll weights, and $\delta s_i$ its local perturbation. Each derivative acts on the channel integral. The signed sum and cross-visit terms follow Eq.~\eqref{eq:Gcal}. A realistic wavelength solution is not characterized by independent per-channel errors alone.
A useful decomposition is
\begin{equation}
\dlami
=
a_0
+
a_1(\lambda_i-\bar\lambda)
+
\sum_{r=1}^{N_{\rm loc}} a_{r+1}\,\psi_r(\lambda_i),
\label{eq:dlam_decomp}
\end{equation}
where $a_0$ is a global zero-point shift, $a_1$ a linear stretch or dispersion-scale error, and $\psi_r(\lambda)$ are localized distortion modes. The corresponding first-order spectral residual is
\begin{equation}
\delta s_i^{(\lambda)}
\simeq
\frac{\partial \mu_i}{\partial\lambda}\,\dlami,
\label{eq:dlam_residual_new}
\end{equation}
so that
\begin{equation}
[\Sigmalam]_{ij}
=
\frac{\partial \mu_i}{\partial\lambda}
\frac{\partial \mu_j}{\partial\lambda}
\Cov(\dlami,\dlamj).
\label{eq:Sigma_lambda_new}
\end{equation}
In matrix form,
\begin{equation}
\Sigmalam
=
\bm G_\lambda\,
\Cov(\dlamvec)\,
\bm G_\lambda^{\mathsf T},
\qquad
[\bm G_\lambda]_{ii}
=
\frac{\partial \mu_i}{\partial\lambda}.
\label{eq:Sigma_lambda_matrix}
\end{equation}
This form allows global, low-order, and local wavelength-calibration modes to be budgeted separately.

\subsection{LSF variability: centroid, width, asymmetry, and intrapixel response}
\label{sec:LSF_expanded}

Let the line-spread function in spectral bin $i$ be parameterized by
\begin{equation}
\betavec_i
=
\big[
c_i^{\rm LSF},\,
\sigma_i,\,
\kappa_i,\,
\pi_i
\big]^{\mathsf T},
\label{eq:beta_LSF}
\end{equation}
where $c_i^{\rm LSF}$ is centroid, $\sigma_i$ width, $\kappa_i$ skewness/asymmetry, and $\pi_i$ an
effective intrapixel-response parameter.
Then the first-order model residual is
\begin{equation}
\delta s_i^{(\rm LSF)}
\simeq
\sum_r
\frac{\partial \mu_i}{\partial \beta_{ir}}\,
\delta\beta_{ir},
\label{eq:dLSF}
\end{equation}
and the corresponding covariance is
\begin{equation}
[\SigmaLSF]_{ij}
=
\sum_{r,t}
\frac{\partial \mu_i}{\partial\beta_{ir}}
\frac{\partial \mu_j}{\partial\beta_{jt}}
\Cov(\delta\beta_{ir},\delta\beta_{jt}).
\label{eq:Sigma_LSF_new}
\end{equation}

When the LSF variation is dominated by a small number of global modes (focus drift, field breathing,
detector-temperature drift), it is advantageous to write
\begin{equation}
\delta\betavec_i = \sum_{u=1}^{N_{\rm LSF}} b_u\,\bm\phi_u(\lambda_i),
\label{eq:LSF_modes}
\end{equation}
which reduces the required covariance product to $\Cov(b_u,b_v)$ rather than a fully dense per-channel parameter covariance.

\subsection{Uncertain extraction weights}
Let $y=\Mproc\dvec$ and vary the calibrated extraction $W\mapsto W+\delta W$. For independent, zero-mean $\delta W$ and random $y$ with mean $\mu_y$, the extra covariance about the mean spectrum is
\begin{equation}
 \Sigma_{\rm ext}=\mathbb E_{\delta W}
       [\,\delta W(\Sigma_y+\mu_y\mu_y\T)\delta W\T\,] .
\label{eq:weights}
\end{equation}
For deterministic but nonzero illumination only the second moment $\mu_y\mu_y\T$ survives. A fixed miscalibration shifts the mean by $\delta W\mu_y$. If the same data train the extraction and deliver the science spectrum, dependence generates additional terms. Propagate the joint nuisance and count samples, or refit extraction on each independent simulated realization. Apply any subsequent filter to the entire result.

Let $K_{\rm det}$ be the calibrated charge-transfer or interpixel-coupling operator. Deterministic channel cross-talk can be written as $K_{\rm xt}=I+C_{\rm xt}$. Each acts on the signal and on previously generated noise at its physical stage. For a fixed mixing matrix $K$,
\begin{equation}
 \mu_{\rm obs}=K\mu,\qquad \Sigma_{\rm obs}=K\Sigma K\T .
\end{equation}
An ignored off-diagonal mixing gives a mean shift $(K-I)\mu$ and can mimic a molecular band. The first-order correction $C_{\rm xt}\Sigma+\Sigma C_{\rm xt}\T$ need not be positive semidefinite. Keep mixing in the response. For uncertain mixing coefficients propagate their covariance via Eq.~\eqref{eq:Gcal}. A stochastic charge redistribution and downstream read noise should be modeled at the stage where each is generated.

\subsection{Fringing and quasi-periodic systematics}
For a plane-parallel etalon define vacuum wavenumber $k=1/\lambda$ and optical path difference $d=2n l\cos\theta_t$, with physical thickness $l$, refractive index $n$ and transmitted angle $\theta_t$. The round-trip phase is $2\pi d k$ plus a reflection phase. A multiplicative fringe on the relevant illuminated counts can be expanded as
\begin{equation}
 \delta g(k)=\sum_j [a_j\cos(2\pi d_j k)+b_j\sin(2\pi d_j k)] .
\label{eq:fringe}
\end{equation}
The fitted quadratures have finite derivatives at zero mean fringe amplitude. An uncertain optical thickness can be propagated around a resolved nonzero fringe, or integrated over its calibration posterior. For fixed amplitude $A$ and uniform phase the exact covariance is $(A^2/2)\cos[2\pi d(k_i-k_j)]$. A distribution in $d$ replaces the cosine by its average. A Lorentzian distribution gives an exponential envelope in $|k_i-k_j|$. Fit material dispersion or incidence-angle changes through $d(k)$ when needed. In a nondispersive cavity the local wavelength period scales as $\lambda^2/d$. Across a band from $0.9\lambda_c$ to $1.1\lambda_c$ it changes by a factor 1.49. Integrate the fringe over each channel when the period is comparable to a resolution element.

\paragraph*{Why these calibration branches cannot be collapsed into generic reserves.}
The common feature of the branches in Sec.~\ref{sec:spec_cal} is that they generate residuals in the \emph{same spectral space} as the molecular templates themselves. Unlike purely diagonal detector-noise terms, they can therefore bias as well as degrade inference. Wavelength-solution errors move spectral structure, LSF changes redistribute it, extraction errors mix it across channels, and fringing superposes additional quasi-periodic structure. For reflected-light HWO spectroscopy, where the signal is weak and broad molecular features may compete with structured covariance, these branches are not secondary nuisances. They are part of the core science error budget and must therefore be either modeled explicitly or represented by validated covariance surrogates.

\section{Detector, electronics, and calibration covariance}
\label{sec:detector_cov}

For independent flat, gain and additive offset errors per pixel, with the appropriate per-visit illumination $I_q$ and the signed extraction weights $w_{iq}$, the detector-side terms reduce to

\begin{align}
[\bm\Sigma_{\rm flat}]_{ij} &= \sum_q w_{iq}w_{jq}I_q^2\,\Var(\delta q_q), \\
[\bm\Sigma_{\rm gain}]_{ij} &= \sum_q w_{iq}w_{jq}I_q^2\,\Var(\delta g_q), \\
[\bm\Sigma_{\rm bg}]_{ij} &= \sum_q w_{iq}w_{jq}\,\Var(\delta b_q),
\label{eq:detector_cov_terms}
\end{align}

The error coefficients are the fractional flat response $\delta q_q$, fractional gain $\delta g_q$, and additive background residual $\delta b_q$. Shared pixels, visits or calibration coefficients require the full joint covariance as in Eq.~\eqref{eq:Gcal}. Known nonlocal detector coupling is propagated before downstream readout noise.

\subsection{Color-throughput, polarization, and shared-visit calibration modes}

Fractional color, throughput and polarization errors multiply the spectrum at their physical point of action, including stellar leakage. For a scalar fractional perturbation the derivative is the respective incident mean, with the planet-free and molecular-null cases treated as in Eq.~\eqref{eq:calA}.

For a lossless radial/tangential retarder with \emph{full} fast--slow retardance $\eta(r)=\eta_p (r/R_p)^2$, let $u=r/R_p$ and let $\phi$ be the pupil azimuth. A consistent eigenphase convention gives
\begin{equation}
 J_{xx}=\cos(\eta/2)+i\cos(2\phi)\sin(\eta/2),\qquad
 J_{yx}=i\sin(2\phi)\sin(\eta/2).
\label{eq:jones}
\end{equation}
Reversing the fast-axis convention changes the corresponding signs. With unit-RMS Zernike $Z_6=\sqrt{6}\,u^2\cos(2\phi)$ on a uniformly illuminated circular pupil, the small-retardance co-polar phase coefficient is $a_6=\eta_p/(2\sqrt6)$ radians and the associated optical-path coefficient is $\lambda a_6/(2\pi)$. The cross-polarized \emph{field} is first order in $\eta$. Its intensity starts at second order when there is no pre-existing cross-polar field. Propagate both components through the coronagraph before forming a detector intensity. For an unpolarized source, sum the output intensities from the two orthogonal input states with half-weights. Diattenuation, analyzer projections and source polarization change these weights and responses \cite{Breckinridge2015}. Drifting analyzer or coating parameters act on leakage as well as planet light.

Finally, shared visit-level calibration modes may be represented by a low-rank basis
\begin{equation}
\delta s_i^{(\rm visit)} = \sum_r u_r(\lambda_i)\,\delta\alpha_r,
\label{eq:dvisit}
\end{equation}
giving
\begin{equation}
[\Sigmavis]_{ij}
=
\sum_{r,t}
u_r(\lambda_i)\,u_t(\lambda_j)\,\Cov(\delta\alpha_r,\delta\alpha_t).
\label{eq:Sigma_visit}
\end{equation}
This branch captures common-mode drifts shared across all spectral channels in a visit or calibration block and is particularly important when a multi-roll or multi-visit HWO sequence is combined into a single extracted spectrum.

\section{Continuum removal, high-pass filtering, and template choice}
\label{sec:filtering}

\subsection{Filtering operator}

If continuum removal or high-pass filtering is applied, the extracted spectrum becomes
\begin{equation}
\svec' = \Hfilt\,\svec,
\qquad
\Sigmas' = \Hfilt\,\Sigmas\,\Hfilt^{\mathsf T},
\qquad
\mvec' = \Hfilt\,\mvec.
\label{eq:filtering}
\end{equation}
Removing broad noise modes can improve a detection statistic that uses approximate covariance weights, or reduce bias from an unmodeled continuum. For a known covariance and the same fitted nuisance space, Eq.~\eqref{eq:info_bound} bounds the information after filtering by that in the full spectrum. Filtering can discard information on broad molecular bands, albedo and the continuum.

\subsection{Why HWO should not assume high-pass filtering by default}

Moderate- and high-resolution studies have examined how high-pass filtering suppresses smooth residuals and discards planetary continuum information \cite{Ruffio2025MHRS}. To compare analysis choices we must specify which parts of the continuum are known, fitted, or subject to model error. A useful criterion must also account for the uncertainty in the weights applied to the retained data.

\subsection{Continuum-retaining versus continuum-removed template spaces}
\label{sec:template_spaces}

For reflected-light HWO spectroscopy, the continuum may contain important information on planetary
radius, albedo, clouds, broad molecular bands, and overall detectability.
It is therefore useful to distinguish two estimator spaces:

\paragraph*{Continuum-retaining space.}
The native extracted spectrum uses
\begin{equation}
\svec_{\rm cont} = \svec,
\qquad
{\Sigmas}_{\rm cont}=\Sigmas,
\qquad
\mvec_{\rm cont}=\mvec.
\end{equation}

\paragraph*{Continuum-removed space.}
A high-pass or nuisance-projection operator removes a low-rank continuum subspace:
\begin{equation}
\Hfilt
=
\bm I
-
\bm U_c(\bm U_c^{\mathsf T}\Sigmas^{-1}\bm U_c)^{-1}\bm U_c^{\mathsf T}\Sigmas^{-1},
\label{eq:Hproj}
\end{equation}
where the columns of $\bm U_c$ span the continuum basis.
The filtered spectrum, covariance, and template are then given by Eq.~(\ref{eq:filtering}).

\subsection{Information after a linear filter}
Take the unfiltered measurement with known $\Sigma>0$ and template $m$. For any deterministic $H$ the retained information is
\begin{equation}
 I_H=m\T H\T(H\Sigma H\T)^+H m\ \leq\ m\T\Sigma^{-1}m=I_{\rm full},
\label{eq:info_bound}
\end{equation}
where $+$ is the Moore--Penrose pseudoinverse on the supported subspace. To see this, whiten $m$ to $q=\Sigma^{-1/2}m$ and define $B=H\Sigma^{1/2}$. The left side is the squared norm of $q$ projected onto the row space of $B$. Equality holds if that space contains $q$. A filter that discards continuum modes makes $H\Sigma H\T$ singular in the original coordinates. For the GLS continuum projector $H=I-U(U\T Q U)^{-1}U\T Q$, Eq.~\eqref{eq:info_bound} reduces to $m\T Q_\perp m$. This gives the same information as fitting the continuum with freely varying coefficients in the full data.

A practical comparison asks how a nominal estimator performs under the \emph{actual} noise and any unmodeled bias. Let $W$ be a proposed symmetric precision and $g=Wm/(m\T Wm)$, or use the nuisance-residualized precision in Eq.~\eqref{eq:qperp}. For true covariance $\Sigma_t$ and residual mean $b_t$ the variance and mean squared error are
\begin{equation}
 \Var_t(\widehat a)=\frac{m\T W\Sigma_t Wm}{(m\T Wm)^2},\qquad
 {\rm MSE}_t(\widehat a)=g\T\Sigma_t g+(g\T b_t)^2.
\label{eq:sandwich}
\end{equation}
For a filtered candidate replace the weight by the filter and its retained-space precision, transported back to the original coordinates. Filtering can improve performance under an inaccurate weighting or a contaminating mean. A test with the correct covariance and identical nuisance freedom obeys Eq.~\eqref{eq:info_bound}. Empirical calibration must include whichever filtering rule is selected.

\section{Resolution, bandwidth, and detector-format trades}
\label{sec:trades}

The choice of spectral resolution for HWO cannot be reduced to the usual intuition that lower resolution is always
favored because it places more photons into each bin. That intuition is valid only in the limit where all noise terms
are diagonal and the continuum itself carries the relevant information. The moment correlated residuals become
important, the problem changes qualitatively: increasing spectral resolution can reduce the overlap between residual
covariance modes and molecular template structure, and can therefore improve detectability even as the photons per bin
decline. The correct trade variable is thus not the per-bin signal-to-noise ratio but the covariance-weighted template
information content, \( \mvec^{\mathsf T}\Sigmas^{-1}\mvec \).

At the same time, higher spectral resolution is not free. It increases the number of detector samples, spreads the
planet signal across more pixels, and amplifies sensitivity to detector and calibration terms. HWO spectroscopy is
therefore governed by a coupled trade among spectral resolution, bandwidth, detector format, extraction footprint, and
the correlation structure of the dominant residuals. This section makes that coupling explicit.

\subsection{Detector-format constraints and scaling with spectral resolution}
\label{sec:R_scaling}

For a spectrograph with resolving power
\begin{equation}
\Rspec(\lambda)\equiv \frac{\lambda}{\Delta\lambda},
\label{eq:R_def}
\end{equation}
the width of channel $i$ is
\begin{equation}
\Delta\lambda_i \simeq \frac{\lambda_i}{\Rspec_i}.
\label{eq:dlam_from_R}
\end{equation}
If the total covered bandpass is $\Bspec\equiv \lambda_{\max}-\lambda_{\min}$ and the channels are
approximately critically sampled, the number of independent spectral bins is
\begin{equation}
N_\lambda
\approx
\int_{\lambda_{\min}}^{\lambda_{\max}}
\frac{d\lambda}{\Delta\lambda}
\simeq
\Rspec\ln\!\left(\frac{\lambda_{\max}}{\lambda_{\min}}\right)
\approx
\Rspec\,\frac{\Bspec}{\bar\lambda}
\qquad
(\Bspec\ll\bar\lambda).
\label{eq:Nlam_scaling}
\end{equation}

If the extraction footprint spans $n_{{\rm spax},i}$ spatial samples and $n_{{\rm pix},\lambda}$ detector pixels per
resolution element in the dispersion direction, then the effective detector footprint per spectral bin is
\begin{equation}
n_{{\rm pix},i}^{\rm eff}
\approx
n_{{\rm spax},i}\,n_{{\rm pix},\lambda},
\label{eq:npix_eff}
\end{equation}
and the total detector usage for one extracted spectrum is
\begin{equation}
\Npix
\approx
\sum_{i=1}^{N_\lambda} n_{{\rm pix},i}^{\rm eff}
\propto N_\lambda.
\label{eq:Npix_total}
\end{equation}
For fixed detector real estate,
\begin{equation}
N_\lambda\,n_{\rm pix}^{\rm eff}\lesssim \Npix^{\rm avail},
\label{eq:detector_budget}
\end{equation}
so increasing $\Rspec$ necessarily forces a reduction in bandwidth, spatial format, or both.

At fixed exposure, the processed planet signal in channel $i$ scales as
\begin{equation}
s_{p,i}
\propto
f_{p,i}\,\tau_{{\rm core},i}\,\eta_{{\rm alg},i}\,C_{\star,i}
\propto
f_{p,i}\,\tau_{{\rm core},i}\,\eta_{{\rm alg},i}\,\Delta\lambda_i
\propto
\Rspec_i^{-1},
\label{eq:Cp_R_scaling}
\end{equation}
so in the photon-limited regime the per-bin planet S/N scales approximately as
\begin{equation}
{\rm S/N}_i^{\rm ph}\propto \sqrt{\Delta\lambda_i}\propto \Rspec_i^{-1/2}.
\label{eq:SN_ph_scaling}
\end{equation}
By contrast, detector-noise terms grow with the extraction footprint,
\begin{equation}
\sigma_{{\rm det},i}^2
\approx
n_{{\rm pix},i}^{\rm eff}\,(N_f r^2+d\,t+N_f c),
\label{eq:det_scaling_bin}
\end{equation}
where $N_f$ counts readouts, $r^2$ is read variance per read, $d$ is dark count rate, and $c$ denotes mean clock-induced charge per frame. The effective detector penalty increases as the spectrum is distributed across more samples. This is the explicit
mechanism by which higher spectral resolution can improve template separability while simultaneously worsening the
instrumental noise budget.

\subsection{General trade logic}

The scientific question is therefore not whether higher spectral resolution increases or decreases the signal in an individual channel, but whether it increases or decreases the information content of the full extracted spectrum after covariance weighting. In the limit of purely diagonal noise, the gain from increasing $\Rspec$ is often modest and can be outweighed by the detector penalty. In the presence of correlated residuals, however, the situation changes: resolving power can decorrelate the signal template from broad covariance modes and can make narrow spectral structure available to matched filtering. This is why moderate or high spectral resolution may outperform a canonical low-resolution mode even when the photons per channel are reduced.

Landman et al.\ found that, for a simulated 1200~K self-luminous planet in the photon-limited regime with 200 spectral bins per spatial element, water detection favored raising the resolving power to about 2000 and then broadening the wavelength coverage within the observing band \cite{Landman2023TradeoffsIFS}. Their optimum was lower for methane and carbon monoxide. For Earth analogs in reflected light, the corresponding trade must use the relevant molecular template, accessible wavelengths, detector noise and chromatic stellar residuals \cite{Ruffio2025MHRS}.

\subsection{Reflected-light HWO considerations}

For HWO reflected-light spectroscopy, the low photon rate naturally pushes intuition toward low spectral resolution.
However, that intuition is incomplete because it assumes that the dominant residuals are diagonal. Once chromatic
speckle covariance, fringing, extraction residuals, or stellar mismatch become important, the preferred resolution is
set by the competition between three effects: the decline in signal per spectral bin as $R^{-1}$, the growth of certain
detector and calibration penalties with detector footprint, and the improved separability of molecular templates from
broad or slowly varying covariance modes as spectral structure becomes more resolved. The correct HWO trade is
therefore not “low-$R$ versus high-$R$” in the abstract, but rather the location of the optimum in the coupled space
of photon statistics, detector format, covariance length scale, and template structure.

This point is especially important for biosignature spectroscopy of Earth analogs. In the low-resolution limit, broad
correlated residuals can overlap strongly with broad molecular bands, making nominal signal-to-noise arguments
misleading. At moderate or high resolution, by contrast, the covariance may project less efficiently onto the molecular
template even though the photons per channel are lower. This is precisely why a covariance-aware trade study can
favor moderate or high spectral resolution over a canonical low-resolution mode. For HWO, the spectroscopic budget
must therefore be capable of quantifying not only the photon penalty of increased resolution, but also the potential
gain in molecular detectability that comes from resolving template structure relative to the dominant correlated-noise
modes.

Table~\ref{tab:channels} evaluates visible and near-infrared comparison bands alongside channels centered on observed terrestrial oxygen and water absorption \cite{Turnbull2006Earthshine}. Stark et al.\ found that discovery near 500~nm and water characterization near $1\,\mu$m were favorable for their specified LUVOIR-B performance assumptions \cite{StarkEtAl2024OptimizedBandpasses}. For a transparent comparison we use 100~mas separation, 6~m aperture and a sharp illustrative inner working angle (IWA) of $3\lambda/D$. The band transmission switches off at $\lambda=\theta D/3=969.6$~nm to the displayed precision. For every transmitted wavelength the assumed core throughput is 0.15, common optical transmission is unity and quantum efficiency is 0.70. A 5772~K photon Planck spectrum is normalized to $1.10\times 10^6$ photons m$^{-2}$ s$^{-1}$ nm$^{-1}$ at 760~nm. There are two 48~h visits, ideal extraction, and a flat $F_0=10^{-10}$ planet continuum. To isolate bandwidth and geometry, each aperture has stationary leakage $2.35F_0$ and sky $1.00F_0$ in equivalent planet-flux units. Effective backgrounds in this comparison scale with the stellar normalization. A real zodiacal spectrum and detector thermal background must be supplied separately for a target study.

With $K_i=F_0 t_{\rm visit}\tau_{\rm core}C_{\star,i}$ integrated only over accessible wavelengths, a continuum planet contributes $K_i$ electrons per occupied aperture per visit. For the signed two-roll estimator the photon-only FRN in ppt is $10^{12}F_0\sqrt{[1+2(2.35+1)]/(2K_i)}$. Width, core throughput and exposure are thus accounted for separately. The simulated covariance in Sec.~\ref{sec:worked} supplies the differential speckles and the test of molecular significance for the oxygen band. The other wavelengths have no assigned differential stability or calibration floor in this calculation.
\begin{table*}[tbp]
\centering
\caption{Channel geometry and photon-only noise for a fixed time, target and throughput prescription. Widths are full widths. The admitted fraction is geometric bandwidth, and $\sigma_{\rm ph}$ is the two-roll continuum flux-ratio standard deviation. A dash indicates zero admitted bandwidth. No entry represents a flight allocation.}\label{tab:channels}
\small
\begin{tabular}{lrrrrr}
\toprule
Mode & Center (nm) & Width (nm) & IWA (mas) & Fraction admitted & $\sigma_{\rm ph}$ (ppt)\\
\midrule
Visible discovery & 500 & 100.0 & 51.6 & 1.000 & 2.71\\
Oxygen A bin & 760 & 2.5 & 78.4 & 1.000 & 16.52\\
Visible comparison & 800 & 5.6 & 82.5 & 1.000 & 11.23\\
Water core bin & 940 & 6.71 & 96.9 & 1.000 & 11.07\\
Near infrared, broad & 1000 & 200.0 & 103.1 & 0.348 & 3.43\\
Near infrared, narrow & 1000 & 7.0 & 103.1 & 0.000 & ---\\
Infrared extension, broad & 1600 & 320.0 & 165.0 & 0.000 & ---\\
Infrared extension, narrow & 1600 & 22.4 & 165.0 & 0.000 & ---\\
\bottomrule
\end{tabular}
\end{table*}
The broad 1000~nm entry measures only the blue accessible part of its band. A smooth physical IWA and off-axis throughput curve should replace this step for instrument design. Table~\ref{tab:channels} documents an auditable photon calculation for these bands. The remaining performance quantities require a measured or simulated wavelength response and disturbance history at the actual working angle \cite{Liu2026HWOArchitectures}.

Equation~\eqref{eq:R_COPP_spec} applies to an alternate reduction such as spectral differential imaging when both pipelines are evaluated at the same science operating point. The control trade below instead varies the disturbance RMS within the ADI reduction and measures the resulting change in recovery.

\section{A reproducible two-roll oxygen-band experiment}\label{sec:worked}

Consider a Sun--Earth analog at 10~pc, with the planet at 1~au projected separation ($100$~mas, or $3.83\,\lambda/D$ at 760~nm for $D=6$~m). We test whether a prescribed absorption profile can be distinguished from a smoothly sloping planet spectrum at a known location. The experiment starts with stochastic wavefront disturbances, generates electron counts in two roll positions, and fits the extracted spectrum. All optical sensitivities, throughputs, backgrounds and template shapes in this section are synthetic inputs. The calculation tests propagation and inference within a specified model. A mission forecast would require independent optical, atmospheric and detector inputs.

\subsection{Flux scale, spectral response and observation}

We use 29 contiguous bins centered at $725,727.5,\ldots,795$~nm, with bin width and Gaussian line-spread function (LSF) FWHM both $2.5$~nm (pre-bin LSF resolving power $R=304$ at 760~nm, with one extracted bin per FWHM). Define $F_0=10^{-10}$ and express flux ratios in units of $F_0$ for this example. The null and injected planet spectra are
\begin{equation}
 f_i(a)=1+0.06x_i-a d_i,\qquad x_i=(\lambda_i-760~\mathrm{nm})/(35~\mathrm{nm}),\qquad a=0,1.
 \label{eq:worked_template}
\end{equation}
The band location follows terrestrial reflected-light observations \cite{Turnbull2006Earthshine}. The intrinsic proxy for the $\mathrm{O}_2$ A band is $\sum_k h_k\exp[-(\lambda-c_k)^2/(2s_k^2)]$, with $(h_k,c_k,s_k)$ equal to $(0.48,760.2,1.35)$, $(0.37,762.3,2.05)$ and $(0.10,765.5,1.25)$, using nm for the last two coordinates. Convolution with the unit-area LSF and averaging over each bin give $d_i$. The largest bin-averaged depth is $0.545$. The parameter $a$ measures the amplitude of this imposed spectral shape. It has no direct conversion to oxygen abundance or atmospheric pressure.

The local stellar photon irradiance is set to $1.10\times10^6$~photons~m$^{-2}$~s$^{-1}$~nm$^{-1}$ across the band. With clear area $\pi(3~\mathrm m)^2$, quantum efficiency $0.70$ and core throughput $0.15$, the effective electron rate per unit planet--star flux ratio is $8.1642\times10^6$~s$^{-1}$ per bin. Each roll integrates for 48~h. A 12~h gap separates the rolls. A flux ratio $F_0$ thus contributes $K=141.08$ planet electrons per on-source aperture per visit. We assume two disjoint extraction apertures between which the planet swaps, ideal extraction with negligible inter-aperture PSF overlap, and a spatially uniform Poisson background of $z=1$ in the adopted flux units per aperture. We use a stationary, orbit-registered extraction model over the 108~h elapsed sequence. A face-on one-year circular orbit would move about 7.7~mas in that interval. This calculation assumes its location is known and tracked. Tracking error, intra-visit smear, optical overlap of the roll images, read noise and additional calibration errors are set to zero.

\subsection{From a disturbance spectrum to electron counts}

A real, zero-mean, unit-variance stationary Gaussian disturbance $u$ is sampled once per hour ($h=1$~h). Its lag correlation is $R_{kl}=\exp[-|t_k-t_l|/(8~\mathrm h)]$. Equivalently its discrete-time, one-sided power spectral density, with $\phi=\exp[-h/(8~\mathrm h)]$, is
\begin{equation}
 S_u(f)=\frac{2h(1-\phi^2)}{1+\phi^2-2\phi\cos(2\pi f h)},\qquad 0<f<(2h)^{-1}.
 \label{eq:worked_psd}
\end{equation}
The simulation uses the sampled process as a piecewise-constant field within each hour. Fluctuations at shorter timescales would require a finer cadence or an additional high-frequency model. In aperture $j\in\{+,-\}$, the stellar leakage in planet-equivalent flux units is $L_{ji}(u)=0.35+|E_0+J_{ji}u|^2$, with $E_0=\sqrt{2}$. The Jacobians, in the corresponding field units, are
\begin{align}
 J_{+i} &= 0.08+0.22\exp[-(\lambda_i-762)^2/(2\cdot4.4^2)]
             +0.035\,\mathrm{i}\sin[(\lambda_i-760)/9],&
 J_{-i} &= -0.55 J_{+i},
 \label{eq:worked_jac}
\end{align}
where wavelengths in this expression are numerical values in nm. The deliberately overlapping chromatic response tests the effect of a disturbance with a shape similar to part of the molecular band. Its amplitude and shape are supplied inputs.

Conditional on the disturbance trajectory, draw independent Poisson counts $N_{vji}$ with means $K[z+\overline{L}_{vji}+p_{vj}f_i(a)]$, where the bar denotes the hourly average in visit $v$ and $p_{A+}=p_{B-}=1$, $p_{A-}=p_{B+}=0$. The estimate
\begin{equation}
 y_i=(N_{A+i}-N_{A-i}-N_{B+i}+N_{B-i})/(2K)
\end{equation}
has expectation $f_i(a)$ and includes shot noise from both on-source and reference apertures. To compute its covariance, let $w_k=+1/96$ in visit A and $-1/96$ in B, $b_i=2\operatorname{Re}[E_0^*(J_{+i}-J_{-i})]$, and $q_i=|J_{+i}|^2-|J_{-i}|^2$. The exact covariance for the discretely sampled Gaussian field and conditional Poisson counts is
\begin{align}
 C_{ij}(a)&=\delta_{ij}\frac{f_i(a)+\langle L_{+i}\rangle+\langle L_{-i}\rangle+2z}{2K}
             +v_1b_i b_j+v_2q_i q_j,\label{eq:worked_cov}\\
 v_1&=w^{\mathsf T}Rw=0.13613,\qquad
 v_2=2w^{\mathsf T}(R\circ R)w=0.15337 .
\end{align}
Here $\langle L_{ji}\rangle=0.35+|E_0|^2+|J_{ji}|^2$ and $\circ$ denotes entrywise multiplication. The two disturbance terms have zero cross-covariance because centered Gaussian third moments vanish. The $v_2$ term uses the Gaussian fourth moment. This finite-window formula retains the actual inter-visit correlation and the quadratic field response. For bin centers $(757.5,760,762.5)$~nm, the physical null covariance is, in flux-ratio squared,
\begin{equation}
 F_0^2 C_{\rm sub}(0)=10^{-22}
 \begin{pmatrix}14.35&15.35&16.47\\15.35&23.09&21.80\\16.47&21.80&26.16\end{pmatrix}.
\end{equation}
The large positive cross-terms come from the shared disturbance. All three photon and optical branch matrices are included in the accompanying data.

\subsection{Held-out molecular recovery and error attribution}

Fit an intercept, slope and band amplitude with design matrix $X=[\mathbf{1},\boldsymbol x,-\boldsymbol d]$. For each adopted null covariance $V$, define $g=V^{-1}X(X^{\mathsf T}V^{-1}X)^{-1}e_3$, $\hat a=g^{\mathsf T}y$, and $z_a=\hat a/\sqrt{g^{\mathsf T}Vg}$. We compare full GLS, $V=C(0)$, to the identical fit using only $V=\operatorname{diag}[C(0)]$, where the latter notation denotes the diagonal matrix of marginal variances. The covariance weights stay fixed when the absorption is injected. Expected variances under injection use $C(1)$, which includes the reduced planet shot noise.

\begin{figure}[tbp]
 \centering
 \includegraphics[width=\linewidth]{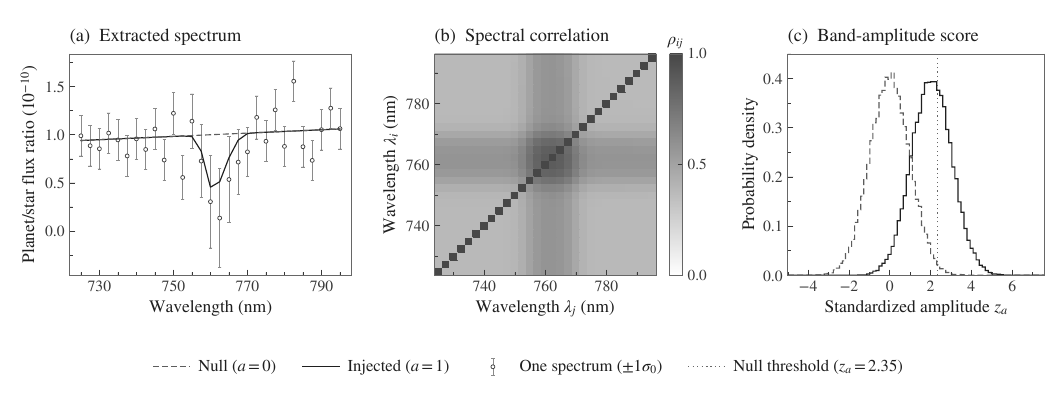}
 \caption{Synthetic oxygen A-band observation. (a) Extracted flux ratios from one injected two-roll observation. Error bars are the marginal null standard deviations. The curves give the continuum-only and injected mean spectra. (b) Correlations $\rho_{ij}=C_{ij}(0)/\sqrt{C_{ii}(0)C_{jj}(0)}$ between the 29 wavelength bins. (c) Distributions of the full-GLS amplitude score $z_a$ in held-out null and injected observations. The dotted line marks the 99th percentile fitted to an independent null ensemble ($z_a=2.35$).}\label{fig:worked_oxygen}
\end{figure}

Figure~\ref{fig:worked_oxygen} shows one spectrum, the model correlation matrix and the distributions of the detection statistic. Table~\ref{tab:worked_recovery} compares independent count simulations against the analytic predictions. A separate 12,000-member null ensemble sets the empirical $99$th percentile for each statistic. A further 30,000 null observations and 30,000 injected observations evaluate the thresholds. The empirical covariance of the held-out null spectra is within $1.48\%$ of Eq.~\eqref{eq:worked_cov} in relative Frobenius norm. The two amplitude fits return mean injected amplitudes of $0.999$. Ignoring cross-channel covariance changes their precision and their detection thresholds.
\begin{table*}[tbp]
\centering
\caption{Single-template oxygen-band recovery at known position. Parentheses give 95\% Wilson intervals from the held-out binomial trials, conditional on the fitted thresholds. The lower panel uses an independent finite-reference experiment, detailed in Sec.~\ref{sec:estimated_weights}. For 12,000 calibration samples, the central 95\% order-statistic interval for the achieved false-alarm probability is $0.83$--$1.19\%$ at a nominal $1\%$.}\label{tab:worked_recovery}
\small
\begin{tabular}{l@{\hspace{1.4em}}r@{\hspace{1.35em}}r}
\toprule
Quantity & With model covariance & With model diagonal\\
\midrule
Formal null standard error of $\hat a$ & 0.487 & 0.613\\
Actual null standard error, analytic / measured & 0.487 / 0.483 & 0.785 / 0.778\\
Injected standard error, analytic / measured & 0.480 / 0.481 & 0.783 / 0.786\\
False alarms at Gaussian threshold $2.326$ (\%) & 0.91 (0.81--1.03) & 3.35 (3.15--3.56)\\
Threshold from independent null ensemble & 2.348 & 2.961\\
Held-out false alarms at fitted threshold (\%) & 0.85 (0.75--0.96) & 0.96 (0.86--1.08)\\
Recovered injections at fitted threshold (\%) & 38.39 (37.84--38.94) & 14.82 (14.42--15.23)\\
\midrule
\multicolumn{3}{l}{\emph{Weights estimated from 17 references (medians across 512 sets)}}\\
& Photon diagonal + fitted mode & Cross-validated shrinkage\\
Actual null standard error of $\hat a$ & 0.574 & 0.729\\
Independent nulls passing fitted threshold (\%) & 0.98 & 0.93\\
Recovered injections at fitted threshold (\%) & 27.6 & 16.0\\
\bottomrule
\end{tabular}
\end{table*}

For fixed full-GLS weights, the photon term contributes $69.5\%$ of the null amplitude variance, coherent linear speckles $30.3\%$, and quadratic speckles $0.25\%$. The corresponding fraction from linear speckles rises to $91.1\%$ with diagonal weights. Removing the optical terms and refitting improves the amplitude standard error from $0.487$ to $0.224$. Removing just the quadratic term gives $0.486$. Thus photons dominate the residual error after optimal weighting in this case, while the chromatic optical mode drives the loss relative to the photon-only limit.

A separate control trade reduces the disturbance RMS by a factor of two at fixed exposure, background and coherent field. The linear and quadratic speckle covariances then fall by factors of four and sixteen, respectively, and the mean leakage entering the Poisson rates changes to $0.35+|E_0|^2+|J_{ji}|^2/4$. Regenerating the electron counts, refitting the full covariance and calibrating a new threshold gives $\sigma_{\hat a}=0.369$ (measured $0.368$), a $24\%$ reduction in standard error. The smaller validation ensembles gave recovery fractions of 38.39\% and 67.66\% at \emph{different realized} false-alarm rates of 0.85\% and 1.12\%. These operating points reflect statistical error in fitting the two thresholds. For a comparison at a common false-alarm probability $\alpha$ under the Gaussian score model, use
\begin{equation}
 P_{\rm rec}=1-\Phi\!\left[\frac{\Phi^{-1}(1-\alpha)\sigma_0-a}{\sigma_1}\right],
 \qquad \sigma_h^2=g^{\mathsf T} C_h g,
 \label{eq:matched_power}
\end{equation}
where $h=0,1$ labels the null and the injection, the flux-dependent shot noise is recomputed under each hypothesis, and $a=1$ here. At $\alpha=0.01$ this gives 39.09\% and 65.28\% for baseline and half RMS. As a separate count-level check, use 160,000 nulls and 160,000 independent injections per control setting. Choosing the threshold at exactly 1,600 null exceedances in each empirical receiver operating characteristic (ROC) gives 38.83\% and 65.48\% recovery, respectively. The nulls define the ROC operating point. They are distinct from the injections and do not provide an independent estimate of that threshold's future false-alarm probability. Mapping the normalized wavefront coordinate to picometers requires an architecture-specific Jacobian.

A unit injected band has a mean formal significance of $2.05$ in the full calculation. A flight exposure-time or abundance requirement needs a physical atmosphere and independently validated optics. A blind search would require an additional bank-level threshold.

Running \texttt{simulation.py} with seed 270954 reproduces the figure, summary metrics, spectra and covariance matrices. Covariance files use physical flux-ratio squared, with rows and columns keyed to bin centers in nm. These products permit independent reconstruction of the estimator and comparison against a separate instrument model.

\subsection{Molecular recovery with covariance estimated from finite references}
\label{sec:estimated_weights}
The full-GLS column of Table~\ref{tab:worked_recovery} uses the analytic molecular-null covariance $C_0=C(0)$. It gives the precision attainable when the spectral response and disturbance statistics are known. To measure the cost of estimating weights, we generate 512 independent reference sets for each of $k=17$ and $30$. Each reference is a fresh two-roll count simulation under the continuum-only molecular null in Eq.~\eqref{eq:worked_cov}. All references in this experiment share the target covariance, including its photon diagonal. In practice, empty locations generally lack the planet continuum's shot noise, and detector position, chromatic speckle response and shared exposures can change both the covariance and effective reference count. Applying these results to an annulus requires a model for those differences. In the $k=17$ case, centering leaves at most 16 independent modes for 29 channels.

For each reference set we fit the intercept, slope and band amplitude with the same design matrix $X$. Let $S$ denote the unbiased sample covariance and $D_S=\operatorname{diag}(S_{11},\ldots,S_{pp})$ for $p=29$. The first estimator uses $(1-\gamma)S+\gamma D_S$. We select $\gamma$ on the supplied $k$ spectra by four-fold cross-validation, minimizing the mean squared predicted band amplitude on held-out molecule-free references over the grid $\{0.05,0.10,0.15,0.20,0.25,0.30,0.40,0.50,0.65,0.80,1\}$. We refit on all $k$ references. As a tuning benchmark, we also choose one fixed $\gamma$ per $k$ by minimizing the median \emph{true} null amplitude uncertainty over 256 separate simulated reference sets. This uses the simulation truth in tuning and gives $\gamma=0.40$ and $0.25$ for $k=17$ and 30. Neither procedure uses the target realizations that evaluate detection.

The second estimator uses an independently known photon covariance $D_{\rm ph}$ and one empirically fitted spectral mode. Let $(\lambda_1,u_1)$ be the largest eigenpair of $D_{\rm ph}^{-1/2} S D_{\rm ph}^{-1/2}$. The estimated covariance is
\begin{equation}
 \widehat C=D_{\rm ph}^{1/2}\big[I+\max(0,\lambda_1-1)u_1u_1^{\mathsf T}\big]D_{\rm ph}^{1/2}.
\label{eq:fitspike}
\end{equation}
The eigenvector and its excess variance are fitted anew in each reference set. This estimator does not use the optical Jacobian to prescribe the direction of the mode. For each fitted amplitude weight $g$ we evaluate $\sigma_0(g)=(g^{\mathsf T} C_0g)^{1/2}$ at the target, irrespective of the assumed covariance used to compute $g$.

\begin{table*}[tbp]
\caption{\label{tab:estimated_gls}Finite-reference oxygen-band precision. The center columns give the median target standard error $\sigma_0(g)$ with the interquartile range across independent sets of references. The last two columns give median single-template detection power (percent) at matched 1\% false-alarm probability under the Gaussian score model. Model benchmarks use fixed weights.}
\centering
\small
\begin{tabular}{l@{\hspace{1.05em}}c@{\hspace{1.05em}}c@{\hspace{1.05em}}c@{\hspace{1.05em}}c}
\toprule
Weights & $\sigma_0$, $k=17$ & $\sigma_0$, $k=30$ & Power, $k=17$ & Power, $k=30$\\
\midrule
Model covariance              & 0.487 & 0.487 & 39.1 & 39.1\\
Model diagonal                & 0.785 & 0.785 & 14.6 & 14.6\\
Shrinkage, cross-validated    & 0.729 [0.693, 0.770] & 0.667 [0.635, 0.699] & 16.9 & 20.3\\
Shrinkage, simulation-tuned   & 0.695 [0.672, 0.721] & 0.642 [0.621, 0.671] & 18.6 & 22.0\\
Photon diagonal + fitted mode & 0.574 [0.552, 0.603] & 0.541 [0.529, 0.557] & 27.8 & 31.5\\
\bottomrule
\end{tabular}
\end{table*}
At $k=17$ cross-validated shrinkage retains 19\% of the reduction in standard error between diagonal and model-covariance weighting. A calibrated photon diagonal plus one fitted mode retains 71\%. Power in Table~\ref{tab:estimated_gls} is evaluated at the same Gaussian size for each filter. In a count-level check we calibrate each fitted filter on 16,000 new null spectra and evaluate it on independent banks of 20,000 nulls and 20,000 injections. The target banks are reused across filters for paired comparisons. Median recovery for the fitted-mode estimator is 27.6\% and 31.2\% at $k=17$ and 30, with median false-alarm rates of 0.98\% and 1.00\%, respectively. The recovery improvement depends on how much of the chromatic disturbance structure can be estimated or supplied by calibration.

\section{Requirement flowdown and machine-consumable deliverables}
\label{sec:deliverables}

A spectroscopic error budget becomes useful to the broader HWO design effort only when it produces products that can
be ingested directly by exposure-time calculators, yield frameworks, and atmospheric-retrieval tools. Narrative
statements about throughput, covariance, or “acceptable residuals” are not sufficient. What downstream tools require
are explicit, machine-readable descriptions of throughput, leakage, covariance, calibration sensitivity, extraction
response, and observing strategy. In practice, this means that the spectroscopy budget must deliver not merely a final
extracted-spectrum covariance, but also the intermediate products needed to validate, decompose, and reinterpret that
covariance across observing modes and analysis choices.

At minimum, for each coronagraph mode, spectrograph mode, and working angle, the budget should provide
wavelength-dependent throughput, wavelength-resolved stellar leakage, an extracted-spectrum covariance model or a
validated compressed surrogate, wavelength-solution covariance, LSF sensitivity information, cross-talk and fringing
surrogates, the extraction operator or an equivalent reduced response matrix, a precise definition of the observing
differential, and metadata that specify which branches are measured, simulated, assumed, or margin-inflated. The role
of the tables below is therefore not merely documentary. They define the minimum interface by which the present
framework can function as a project-level product rather than as a self-contained theoretical analysis.

A receiving tool must be able to reproduce the same observable. Deliver the wavelength grid and ordering, the observing differential, the flux normalization, the retained signal response, the residual bias and the total covariance for each hypothesis. State whether array elements denote integrated counts, count rates, or dimensionless flux ratios. Keep both dimensions on every covariance axis. For example, the numerical unit for a covariance of electron counts is (electrons)$^2$. Tables~\ref{tab:interface} and \ref{tab:branches} specify a minimal interface independent of file format.

\begin{table*}[tbp]
\centering
\caption{Interface products for a defined target, observing sequence, separation, mask, WFSC state and reduction. The dimensions $n_d,n_\lambda,n_\xi$ denote the number of detector samples, extracted channels and joint nuisance parameters.}\label{tab:interface}
\small
\begin{tabular}{@{}p{.225\linewidth}p{.212\linewidth}p{.49\linewidth}@{}}
\toprule Product & Shape or units & Required content\\ \midrule
Spectral and visit axes & Edges in nm, times in s & Bin integration, resolving power, live time, roll geometry, gap and data selection.\\
Flux normalization & $n_\lambda$ rates, e$^-$/s & Reference spectrum, common transmission, QE, off-axis core, aperture and flux-ratio convention.\\
Mean response and bias & $n_\lambda$ outputs per hypothesis & Expected spectrum, residual bias, intrinsic template units, model derivatives and continuum basis.\\
Operators & $L$ of size $n_\lambda\times n_d$ & Physical mixing, subtraction, extraction, optional filtering, and either the mean response $LR$ or an equivalent tested representation.\\
Covariance & $n_\lambda\times n_\lambda$ & Native counts$^2$ or flux-ratio$^2$, null and alternative, modes and cross terms, calibration state and rank/support.\\
Estimator and search & Per tested template or bank & Weights, nuisance model, null calibration and sample size, operating threshold, missed-detection rate and uncertainty.\\
\bottomrule
\end{tabular}
\end{table*}

\begin{table*}[tbp]
\centering
\caption{Products needed to transfer individual errors. Report a native parameter covariance with its units, or the propagated spectral covariance in flux-ratio squared together with its response. Identify shared drivers across rows.}\label{tab:branches}
\small
\begin{tabular}{@{}p{.235\linewidth}p{.69\linewidth}@{}}
\toprule Driver or response & Product and convention\\ \midrule
Photon and detector noise & Per-visit, per-sample expected counts by source. Read variance per frame, dark rate, CIC per frame, photon-counting response, and stage at which each enters.\\
Coherent stellar leakage & Complex field and Jacobians versus field and wavelength, residual-state PSD and temporal windows or equivalent samples. Include mean leakage, differential bias and covariance.\\
Wavelength and LSF & Calibration modes for displacements (nm), line widths (nm), asymmetry and sampling. Supply their joint covariance, cross-visit behavior and flux response.\\
Fringe and polarization & Wavenumber-domain optical delays and quadratures, Jones responses, eigenphase definition, leakage level and calibration covariance.\\
Flat, color, visit drift & Multiplicative coefficients, additive offsets, their joint covariance and the per-visit illuminated spectra to which they apply.\\
Extraction and cross-talk & Fixed mixing matrix and extraction weights, the mean illumination, and fitted uncertainties or ensembles of the complete calibrated reduction.\\
Astrophysical background & Sky morphology and mean by visit, residual stellar mismatch, variability and motion, and any priors on model discrepancy.\\
\bottomrule
\end{tabular}
\end{table*}

The accompanying code generates the wavelength-indexed null and injected covariances, the photon, linear-speckle and quadratic-speckle components, an empirical null covariance, channel spectra, detection metrics and the physical-control trade. Covariance CSVs are in flux-ratio squared. The bias model and assumed zero residual biases are specified by the forward model. 

For practical closure, each product in Tables~\ref{tab:interface} and \ref{tab:branches} should be delivered not as a single architecture-wide quantity, but as a channelized product keyed to $(m_{\rm mask},m_{\rm band},m_{\rm WFSC},m_{\rm COPP})$. In particular, the visible and retained NIR channels should carry separate values of $\tau_{\rm core}$, $\zeta_{\rm floor}$, $\Sigma_{f_p}$, and the relevant calibration covariances, so that alternate masks (e.g., vortex, PIAA, photonic concepts) and alternate COPP branches can be assessed without reinterpreting the bookkeeping itself.

\section{Validation strategy}
\label{sec:validation}

The analytic framework developed here is intended to support requirement flowdown, trade studies, and cross-tool
consistency \cite{Stark2025ETCValidation}, but it can only serve that role if its covariance branches are validated against higher-fidelity models and pipeline-level behavior. Validation is therefore not external to the error budget; it is part of the closure itself.
For HWO spectroscopy, validation must proceed at three coupled levels: first, that the analytic covariance model captures the dominant residual structure generated by time-dependent coronagraph and spectrograph disturbances; second, that estimator-level quantities such as planet and molecule significance agree with injection-recovery behavior; and third, that the assumed null statistics used for template-bank searches remain valid in the presence of non-Gaussian residuals and finite-sample covariance estimation.

A practical validation sequence is as follows:
\begin{enumerate}
\item propagate disturbance ensembles through a time-dependent coronagraph and spectrograph and compare the isolated stellar-intensity covariance with Eq.~\eqref{eq:speck}. For a full noisy cube, include the conditional photon and calibration terms of Eqs.~\eqref{eq:total_cov} and \eqref{eq:ledger};
\item inject synthetic planets and molecules into raw or partially calibrated data cubes, then verify that the predicted
$\SNR_{\rm spec}$ and molecular significance agree with recovery statistics;
\item validate wavelength, LSF, fringing, and extraction covariance branches using dedicated calibration sequences and
synthetic perturbations;
\item compare continuum-retaining and high-pass-filtered retrievals under matched covariance assumptions; and
\item stress-test the Gaussian assumption by measuring off-source residual distributions and false-positive behavior in
whitened template space.
\end{enumerate}

\subsection{Validation of empirical null statistics and template-bank thresholds}
\label{sec:null_validation}

Validation of the covariance branches alone is not sufficient for a spectroscopy budget whose science closure depends
on matched filtering and template-bank searches. One must also validate the detection statistics implied by the adopted
template bank, including the degree to which the assumed null distribution remains accurate after whitening,
post-processing, and finite-sample estimation of the covariance itself. This is particularly important for high-contrast
spectroscopy, where the residual distribution need not be Gaussian and where the effective number of trials can be large
when the search covers many spatial locations, spectral templates, Doppler shifts or separately tested visit products.

A practical validation procedure is therefore:
\begin{enumerate}
\item whiten off-source extracted spectra on the supported subspace using an independently calibrated project covariance,
$\tilde{\svec}=(\Sigmas^+)^{1/2}(\svec-\bm\mu_0)$;
\item evaluate the full bank of planet and molecular detection statistics on those off-source samples for planet detection, and on continuum-planet simulations or suitable spectra for a molecule-absent null;
\item estimate the survival function of the bank maximum over independent null realizations, and infer an effective trial count at the operating threshold if required;
\item verify by injection-recovery that the predicted $\PMD$ from Eq.~\eqref{eq:PMD_spec}, or $1-P_{\rm rec}$ from Eq.~\eqref{eq:matched_power} for unequal variances, matches the realized
missed-detection fraction; and
\item report any deviation from the Gaussian-null approximation as a correction to the operational threshold rather than
as an untracked reserve.
\end{enumerate}

This validation is especially important when the residuals are non-Gaussian, spatially varying, or strongly influenced
by the post-processing pipeline.

For the baseline channels, test injection throughput and recovery across the oxygen and water features and nearby continuum. Validate additional near-infrared modes only when their working angles admit the target. For a blind search, use nulls representative of the full spatial and template bank.

\subsection{Count statistics and optical propagation}
For $n$ equal-duration rolls, consider $n$ disjoint apertures. In each aperture subtract the mean of the $n-1$ planet-free rolls from the occupied roll, then sum the $n$ differences. Independent Poisson draws have means of 3 planet, 6 leaked stellar, 4 sky and 0.5 dark electrons per aperture per exposure, with the planet confined to the occupied aperture. The sum has variance $n[3+(1+1/(n-1))(6+4+0.5)]$ in squared electrons. For $n=2,3,5$ this gives $48.00,56.25,80.625$. Simulation gives $48.21,56.47,80.62$. All three shared backgrounds acquire the reference penalty. Overlapping apertures, unequal weights or repeated reference frames require the full covariance of the weighted samples.

An ideal binary photon counter records an event with probability $p=1-e^{-\mu}$ for Poisson occupancy $\mu$. For 0.10 photo/dark events plus 0.01 clock-induced events per pixel per frame with unit acceptance, $p=0.10417$. Forty independent frames give event-count variance $40p(1-p)=3.733$ and simulation gives $3.728$. An electron-multiplying CCD operated in analog mode at high gain has an input-referred multiplication variance factor approaching two. In thresholded mode the probability of crossing threshold depends on the number of entering electrons and the gain distribution. Precision modeling uses those conditional acceptance probabilities, read-noise false events, per-frame clock-induced charge and the live exposure time \cite{EMCCDPhotonCounting,Nemati2023RomanErrorBudget}.

Two optical checks test wavelength and polarization conventions. For a constant round-trip optical path difference of $30\,\mu\mathrm{m}$, across $0.77(1\pm0.10)\,\mu\mathrm{m}$ the phase $2\pi(30\,\mu\mathrm{m})(1/\lambda-1/\lambda_0)$ differs from its wavelength-linear tangent by up to 2.72 rad. On 17 equally spaced wavelengths, independent zero-mean sine and cosine coefficients with standard deviation 0.002 give a fractional covariance $(0.002)^2\cos(\phi_i-\phi_j)$. The sample covariance differs by 0.47\% in relative Frobenius norm, even though the nominal fringe amplitude vanishes. For a uniformly illuminated circular pupil with a radial retarder and full differential edge eigenphase $\eta_p=0.02$ rad, we independently integrate the exact Jones pupil \cite{Breckinridge2015}. For $Z=\sqrt{6}\,r^2\cos2\theta$, with unit pupil radius, the co-polar phase coefficient is 0.00408250 rad, consistent with $\eta_p/(2\sqrt{6})=0.00408248$ rad. The area-averaged power in the cross-polar component is $(1-\sin\eta_p/\eta_p)/4=1.667\times10^{-5}$ of the incident power. A dark-hole intensity requires propagating that field through the coronagraph.

An extraction test applies a centered, two-mode random matrix $\delta W$ to an independent three-pixel vector $x$ with mean $(10,6,3)$. The predicted trace of $\operatorname{Cov}(\delta W x)$ is 5.381 using the full second moment $E[xx^T]$, or 0.123 using only $\operatorname{Cov}(x)$. The empirical trace is 5.373. A separate pair of three-sample Gaussian visits has drifting means and heterogeneous variances. Writing $\Delta M=l^Tx$, $\Delta V=x^T A x$ and $x\sim N(\mu,K)$ gives $\operatorname{Cov}(\Delta M,\Delta V)=2l^TKA\mu$. The predicted mean of $\Delta V$, its variance, and its covariance with $\Delta M$ are $-0.7584$, $8.378$, and $2.023$, respectively. The sample values are $-0.7500$, $8.394$, and $2.024$. Appendix~\ref{app:checkparameters} gives the coefficients, distributions and input moments for both calculations.

\subsection{Weights, fitted noise and spectral diversity}
For common and difference unit vectors $u=(1,1)/\sqrt{2}$ and $v=(1,-1)/\sqrt{2}$, take a signal $m=u+0.6v$ and true covariance $C=100uu^T+vv^T$. For a fixed linear statistic $w^Ts$ its squared signal-to-noise ratio at unit amplitude is $(w^Tm)^2/(w^TCw)$. Optimal weighting gives 0.370, projection onto $v$ gives 0.360 and weighting by only the diagonal gives 0.0184. Using the measured variance of independent noise realizations gives 0.368, 0.358 and 0.0184, respectively. Filtering helps the poorly weighted estimator in this example. The optimally weighted full observation retains the most information. In 2,000 additional seeded trials with random eight-dimensional templates, positive-definite covariances, and linear maps retaining one to seven coordinates, the largest filtered-to-full information ratio was 0.999987.

Finite-sample calibration depends on which observations supply the noise estimate. For a fixed scalar score $X_0$ at the target and $k$ independent off-target scores from a common Gaussian null with unknown mean and variance, use their sample mean $\bar X$ and unbiased sample variance $s_X^2$. Then \cite{Mawet2014SmallSampleStats}
\begin{equation}
 T=\frac{X_0-\bar X}{s_X\sqrt{1+1/k}}\ \sim\ t_{k-1}.
\end{equation}
For $k=12$ references, a one-sided false-alarm probability of $10^{-3}$ requires $T>4.025$ (known-noise normal threshold 3.090). The simulations give 114 null exceedances in 120,000 tests. A target mean displaced by five true standard deviations at equal variance has power 0.748 from a noncentral $t_{11}$ and 0.749 in simulation. Scores that share rolls, overlap spatially or reuse the same data to fit whitening weights require empirical calibration of the complete template-bank maximum on independent null realizations.

For a fully accessible, one-resolution-element-wide annulus at $3\lambda/D$, a conservative geometrical count $\lfloor 2\pi(3)\rfloor=18$ leaves 17 reference elements after excluding the target. The count assumes independent resolution elements. At the one-sided Gaussian $5\sigma$ tail probability $2.87\times10^{-7}$, the $t_{16}$ threshold is $7.980$, corresponding to a target excess of $8.211s_X$ above the reference mean. A 97-channel covariance estimated from these 17 centered reference spectra has rank at most 16. One possible regularization is $(1-\gamma)S+\gamma D$ with a physically motivated positive-definite target $D$. In an illustrative unit-variance case $D=I$ and the true channel covariance is $0.4\delta_{ij}+0.6\exp(-|i-j|/7)$. An independent set of 256 simulated calibration spectra selects $\gamma=0.8$ by Gaussian likelihood on a prespecified grid. The raw covariance has rank 16 and the regularized minimum eigenvalue is 0.8. On 1,024 fresh spectra the mean negative log likelihood decreases from 48.78 for $I$ to 43.42 for the selected estimator (common additive constant omitted). This exercise tests a regularization rule. Trials at the $5\sigma$ tail still require independently calibrated score distributions and sufficient null statistics.

At separation $\rho$ in $\lambda_0/D$ units, two rolls separated by $\Delta\theta$ displace the planet by $2\rho\sin(|\Delta\theta|/2)$. Spectral differential imaging rescales each image by $\lambda_0/\lambda$ to register diffraction speckles. The planet then moves radially by $\rho\lambda_0|1/\lambda_1-1/\lambda_2|$ \cite{Marois2006ADI,SparksFord2002}. At $\rho=3$, a $10^\circ$ roll gives 0.523 resolution elements and a $\pm10\%$ band gives 0.606 from blue to red. Both displacements are smaller than one resolution element, so a reference can subtract part of the planet. Inject the wavelength-dependent spectrum through the chosen reference selection and basis construction \cite{Pueyo2016FMKLIP}. Orbital motion also matters for long integrations. A face-on circular Earth orbit at 10 pc moves 7.17 mas in 100 h, or $0.274\,\lambda/D$ at 760 nm for $D=6$ m. A time-dependent planet response can follow a known ephemeris. A search over trajectories adds trials to the null calibration.

\paragraph{A broad-band morphology check.} A water proxy centered at $\lambda_c=0.940\,\mu\mathrm{m}$ \cite{Turnbull2006Earthshine} illustrates the need to retain neighboring continuum channels \cite{StarkEtAl2024OptimizedBandpasses}. Bin-average a synthetic Gaussian depression of fractional depth 0.15 and width $\sigma_\lambda=0.015\,\mu\mathrm{m}$ into 28 full $R=140$ bins beginning at $0.90\,\mu\mathrm{m}$ and ending at $1.0993\,\mu\mathrm{m}$. Fit a constant and slope along with the template amplitude. For independent fractional errors of 0.03 per bin, the expected amplitude significance is 6.61. At identical diagonal noise, the covariance $C_{ij}=0.03^2[\delta_{ij}+\exp(-|\lambda_i-\lambda_j|/\ell)]/2$ with $\ell=0.02\,\mu\mathrm{m}$ gives 5.41. For a $0.100$ arcsec separation, a 6 m telescope and a hard inner working angle of $3\lambda/D$, only wavelengths shorter than $0.96963\,\mu\mathrm{m}$ are accessible. Dropping the partially transmitted edge bin leaves ten complete bins ending at $0.96664\,\mu\mathrm{m}$. Refitting the constant and slope on those bins gives 4.35 and 4.22 for the independent and correlated cases, respectively. One isolated $1.00\,\mu\mathrm{m}$ bin has zero remaining amplitude information after fitting even a free constant. These values test band coverage and spectral weighting. A water-abundance forecast would require radiative-transfer spectra, cloud and albedo degeneracies, and a validated instrument response.

\section{Discussion}\label{sec:discussion}

\subsection{Which optical errors limit a molecular measurement?}
The oxygen example illustrates two different engineering questions. For the weights that minimize variance in the baseline observation, counting statistics contribute about 70\% of the residual variance. Yet removing the optical terms and refitting the weights would improve the amplitude uncertainty from 0.487 to 0.224. The apparent difference arises because the fit already suppresses spectral directions strongly contaminated by the optics. Removing a disturbance allows those directions to carry molecular information again. A ranking of variance contributions at fixed weights therefore answers a different question from a design trade in which the weights and mean photon rates are recomputed. The latter calculation is needed to set a wavefront-control tolerance.

The chromatic response was selected to overlap part of the oxygen feature. A disturbance of the same RMS whose response follows only a constant or a smooth slope would be largely absorbed by the fitted continuum in this example. A tolerance stated in terms of RMS wavefront error alone cannot distinguish those cases. Converting the normalized control change into picometers requires a physical field Jacobian at the working angle, roll, polarization and wavelength of interest. Changes in the mean residual starlight must also be propagated to the shot-noise term.

\subsection{What can be learned from nearby reference spectra?}
With the model covariance, full GLS has an uncertainty of 0.487. This is the benchmark for an estimator supplied with the true noise model. An observation supplies a small number of calibration samples, often drawn from other positions. The nearby-reference experiment in Sec.~\ref{sec:estimated_weights} separates three sources of information: marginal channel variances, the known photon diagonal, and a fitted chromatic mode. It measures what each permits for the same molecular template after fitting the two continuum coefficients. A full $29\times29$ empirical covariance cannot be inverted using 17 centered spectra. The physical noise budget helps most when it specifies a component that can be tested independently, leaving fewer optical parameters to infer from the local data.

A nearby speckle need not have the same coherent field phase, detector history or subtraction throughput as a speckle at the planet position. The finite-reference experiments assume a common covariance, so their sampling dispersion does not include a target-to-reference mismatch. Disjoint calibration visits, independent injection positions, and tests across azimuth are ways to quantify that mismatch. Reference samples used to choose a noise model must also be kept distinct from the data used to characterize false alarms for that fitted model.

\subsection{Implications for reflected-light spectroscopy}
For broad molecular bands, the continuum can carry information about albedo, clouds and planetary radius. The nuisance basis determines how much of that information is available in a molecular test. For the water example, changing which continuum bins are accessible at the assumed inner working angle changes the result even at fixed resolution and per-bin noise. The corresponding oxygen experiment uses a single predeclared template and position. Converting a recovered amplitude into an abundance or a blind-search detection probability would require a radiative-transfer model, atmospheric and geometric nuisance parameters, and a separately calibrated search bank.

The HWO performance studies of Ruffio et al., Wolff et al.\ and Wang et al.\ establish how correlated residuals influence molecular detections and atmospheric retrievals \cite{Ruffio2025MHRS,Wolff2026Correlated,Wang2026Correlated}. The result here is a way to supply the input covariance to such calculations, with separate physical terms for coherent leakage, its photon noise and spectrograph calibration. Its decisive empirical test will be whether independently measured optical and calibration inputs predict the recovered spectrum and false-alarm distribution of a different dataset.

\section{Conclusions}
\label{sec:conclusions}

We have developed a dedicated analytic error-budget framework for HWO spectroscopy in which the covariance of the
extracted spectrum is the primary science-facing quantity. The numerical baseline is a two-roll, OS-1-inspired observing sequence. The oxygen-band calculation propagates the field response and visit moments into molecular recovery. The visible and near-infrared channel comparisons quantify throughput, geometry and photon noise. The oxygen-band simulations and the finite-reference experiment distinguish the precision available with the model covariance from the precision attainable when its spectral structure must be estimated.

For reflected-light spectroscopy of
Earth analogs, a scalar per-channel signal-to-noise ratio is not an adequate descriptor of performance. Once correlated
residuals become comparable to or larger than diagonal noise terms, planet detection, molecule significance, and
retrieval precision are all governed by covariance-weighted template overlaps in the extracted-spectrum space.

Within that framework, several implications follow. Spectroscopy requires a separate error budget from imaging because
its dominant limiting terms are intrinsically spectral and cannot be reduced to scalar FRN-like closure. A reviewable
HWO spectroscopic budget must therefore carry mean stellar-leakage shot noise, differential residual covariance,
detector and calibration covariance, and astrophysical mismatch as distinct branches rather than collapsing them into a
single phenomenological floor. The optical disturbance problem and the spectroscopic inference problem are then linked
naturally by wavelength-dependent coronagraph Jacobians and extraction operators, which permit the residual-starlight
covariance to be propagated directly into the estimator space relevant for biosignature detection.

The framework also makes clear that wavelength solution, LSF variability, cross-talk, fringing, extraction residuals,
and detector nonidealities are not secondary corrections. They are first-class branches of the spectroscopic error budget
because they can project strongly onto the same spectral modes used for planet and molecule detection. Similarly,
spectral resolution is not merely a detector-noise penalty: it participates in a coupled trade with bandwidth, detector
format, extraction footprint, and the correlation structure of the dominant residuals. The scientifically relevant trade
variable is therefore not the signal-to-noise ratio in an individual bin, but the covariance-weighted information
content of the full spectrum.

In the oxygen example, supplying the model covariance yields a predicted band-amplitude uncertainty of 0.487. With 17 independent reference spectra, estimating a single chromatic mode on top of a known photon diagonal yields a median of 0.574, while cross-validated diagonal shrinkage gives 0.729. These values assume the reference covariance transfers to the target. At matched 1\% empirical false alarms, halving the modeled disturbance RMS increases count-level recovery from 38.83\% to 65.48\%. The simulation thus makes explicit how an optical change and an uncertainty in the statistical weights enter the same detection decision.

Finally, a project-closing spectroscopy budget must produce machine-consumable products rather than only narrative
allocations. These include wavelength-dependent throughput, mean leakage, extracted-spectrum covariance, calibration
covariance branches, extraction and filtering operators, and the metadata needed to validate template-bank statistics
and operational thresholds. In that form, the present framework provides the missing systems-engineering bridge
between coronagraph stability, spectrograph calibration, extraction algorithms, and biosignature retrieval. It is
intended to serve as the spectroscopy-specific counterpart to the broader HWO disturbance-to-FRN framework and as a
foundation for quantitative reflected-light trade studies across observing modes and instrument architectures.



\section*{Acknowledgments}
The work described here was carried out at the Jet Propulsion Laboratory, California Institute of Technology, Pasadena,
California, under a contract with the National Aeronautics and Space Administration.
\textcopyright\ 2026. California Institute of Technology. Government sponsorship acknowledged.

\appendix
\section{Numerical inputs for the independent checks}
\label{app:checkparameters}
All numbers in these two tests are dimensionless. For the extraction test, independently
draw the three-pixel vector $x\sim{\cal N}(\mu_x,C_x)$ and the two extraction
coefficients $g\sim{\cal N}(0,K_g)$ with
\begin{equation}
 \mu_x=(10,6,3)^{\mathsf T},\quad
 C_x=\begin{pmatrix}2&0.4&0\\0.4&1&0.2\\0&0.2&0.8\end{pmatrix},\qquad
 K_g=\begin{pmatrix}1&0.3\\0.3&0.5\end{pmatrix}.
\end{equation}
Use $\delta W=g_1 B_1+g_2 B_2$ with
\begin{equation}
 B_1=\begin{pmatrix}0.10&0.20&0\\0&-0.10&0.20\end{pmatrix},\qquad
 B_2=\begin{pmatrix}-0.05&0&0.10\\0.10&0&0.05\end{pmatrix}.
\end{equation}
The centered output $\delta W x$ has covariance
$\sum_{j,k}(K_g)_{jk}B_j(C_x+\mu_x\mu_x^{\mathsf T})B_k^{\mathsf T}$.
The resulting matrix has diagonal $(4.67250,0.70805)$ and off-diagonal $0.63880$.
Omitting $\mu_x\mu_x^{\mathsf T}$ gives diagonal $(0.07650,0.04680)$
and off-diagonal $-0.00520$. The corresponding traces are $5.38055$ and $0.12330$.
The sample trace is $5.37272$ with Monte Carlo standard error $0.02059$.

For the visit test, let $X\sim{\cal N}(\mu,K)$ with six samples in temporal order,
the first three in visit A and the last three in visit B. Set
\begin{align}
 \mu&=(-1,0,2,0,1,3)^{\mathsf T},\qquad
 d=(0.4,0.7,1.3,0.8,1.6,2.3)^{\mathsf T},\\
 K_{ij}&=d_i d_j(0.6)^{|i-j|},\qquad
 l=(1,1,1,-1,-1,-1)^{\mathsf T}/3,\\
 P&=(I_3-\mathbf1\mathbf1^{\mathsf T}/3)/3,\qquad
 A=\operatorname{diag}(P,-P).
\end{align}
The A-minus-B differences are $\Delta M=l^{\mathsf T}X$ and
$\Delta V=X^{\mathsf T}AX$. Each visit variance uses the divisor three.
Direct substitution gives
\begin{align}
 {\mathbb E}\Delta V
   &=\operatorname{tr}(AK)+\mu^{\mathsf T}A\mu=-0.75840,\\
 \operatorname{Var}(\Delta V)
   &=2\operatorname{tr}(AKAK)+4\mu^{\mathsf T}AKA\mu=8.37762,\\
 \operatorname{Cov}(\Delta M,\Delta V)
   &=2l^{\mathsf T}KA\mu=2.02306 .
\end{align}
The corresponding simulated values are $-0.74997\pm0.00836$, $8.39351\pm0.05327$ and $2.02372\pm0.01341$, where uncertainties are Monte Carlo standard errors. For a sample mean, variance, covariance or covariance trace, these errors are estimated from the sample standard deviation of the observation, squared centered residual, centered residual product, or squared centered vector norm,
respectively, divided by the square root of the number of draws.
Both tests use 120,000 independent draws. 

The separate water-band morphology test uses the Gaussian center
$\lambda_{\rm H_2O}=0.940\,\mu\mathrm{m}$, width
$\sigma_\lambda=0.015\,\mu\mathrm{m}$ and peak fractional depth $0.15$.
For full bin edges $a_i,b_i$ the template is
\begin{equation}
 m_i=-\frac{0.15\,\sigma_\lambda\sqrt{2\pi}}{b_i-a_i}
 \left[
 \Phi\!\left(\frac{b_i-\lambda_{\rm H_2O}}{\sigma_\lambda}\right)-
 \Phi\!\left(\frac{a_i-\lambda_{\rm H_2O}}{\sigma_\lambda}\right)
 \right],
\end{equation}
where $\Phi$ is the standard normal cumulative distribution. Use the same
center before and after imposing the working-angle cut. For the ten complete
accessible bins, shifting only the center to $0.942\,\mu\mathrm{m}$ changes the
independent and correlated significances from $4.350$ and $4.219$ to $4.050$
and $3.981$, respectively.

%

\end{document}